\documentclass[12pt]{article}

\usepackage{amsmath,amssymb}
\usepackage{fullpage}
\usepackage{diagbox}
\usepackage{caption}
\usepackage{multirow}
\usepackage{amsthm}
\usepackage{pdfpages}
\usepackage{outlines}
\usepackage{array}
\usepackage{makecell}
\usepackage{thm-restate}

\usepackage{mathrsfs}
\usepackage{comment}
\usepackage{times}
\usepackage{framed}
\usepackage[colorlinks=true, linkcolor=blue, urlcolor=blue, citecolor=blue]{hyperref}
\newenvironment{proofof}[1]{ {\noindent \em Proof of #1.}\/}{\hfill\qedsymbol\bigskip}

\theoremstyle{plain}
\newtheorem{theorem}{Theorem}
\newtheorem{lemma}[theorem]{Lemma}

\newtheorem{corollary}[theorem]{Corollary}
\newtheorem{observation}[theorem]{Observation}

\newtheorem{definition}{Definition}

\newcommand{\hide}[1]{}

\newcommand{\remove}[1]{}
\newcommand{\suppress}[1]{}

\newcommand{\eps}{\epsilon}

\DeclareMathOperator{\diam}{diam}

\DeclareMathOperator{\ecc}{ecc}

\DeclareMathOperator{\ddim}{ddim}

\newcommand{\lambopt}{\lambda^\star}
\newcommand{\contr}[2]{{#1}_{/#2}}
\newcommand{\set}[1]{\{#1\}}
\newcommand{\age}{{\bf a}}

\usepackage[utf8]{inputenc}
\usepackage{microtype}
\usepackage{algorithmic}
\usepackage[ruled]{algorithm}
\usepackage{tikz}
\usepackage{array}
\usetikzlibrary{cd}
\usetikzlibrary{calc}

\newcommand{\yair}[1]{\textbf{\color{blue}
[YAIR: #1]}\marginpar{\textbf{\color{blue}**}}\typeout{
\the\inputlineno: #1}}

\newcommand{\alon}[1]{\textbf{\color{purple}
[ALON: #1]}\marginpar{\textbf{\color{purple}**}}\typeout{
\the\inputlineno: #1}}

\newcommand{\myemph}[1]{{\color{red}#1}}

\begin{document}
\author{Alon Hovav}
\title{\boldmath Approximating optimal labelings for temporal connectivity in doubling and other graphs}
\maketitle

\begin{abstract}
A temporal graph is a graph in which each edge is assigned a set of discrete time labels, representing time points at which the edge can be used in a path.
A temporal graph is temporally connected if there is a temporal path from every vertex to every other vertex, i.e. a path with strictly increasing labels.
\emph{Minimum Aged Labeling} (MAL) is the following problem: given a connected undirected graph $G$ and a age parameter $\age$, what is the minimal number of time labels required in order to make $G$ temporally connected, such that the maximum time label is at most $\age$?
\emph{Minimum Labeling} is the problem obtained by setting $\age = \infty$.
Carnevale et. al. \cite{CDO25} have shown that MAL is hard to approximate by a factor of $2^{\log^{1-\delta}n}$ for any $\delta \in (0,1)$ even for fixed diameter graphs when $\age = \diam(G)$.
In this paper we generalize these problems to \emph{Weighted Minimum Aged Labeling} (WMAL) and \emph{Weighted Minimum Labeling} (WML), in which each edge is given a weight and the time it takes to traverse an edge depends on its weight.
We give a $2$-approximation algorithm for WMAL on trees for any age parameter $\age \geq \diam(G)$, and show that for every constant $C \in (1,2)$ this algorithm can be utilized in order to obtain a constant factor approximation for WMAL with $\age \geq C\diam(G)$ in graphs with constant doubling dimension.
In cycle graphs, we provide a constant factor approximation for MAL, and characterize the weight of the optimal solution.
We also provide an exact algorithm for WML in cactus graphs, highlighting structural differences from the unweighted problem.
This work was fully created by me personally, without any use of AI tools - I finished working on it long before AI became good at mathematical research, but it wasn't published.
I choose to publish it now as it was written, without editing it or expanding it using AI, since it was the first research project I did by myself, and it is a remnant of a vanishing academic era which I deeply miss.
\end{abstract}

\section{Introduction}

A dynamic graph is a graph with a topology that changes over discrete units of time.
Such models are useful in describing network problems from various real world fields.
In this work we consider a specific case of dynamic graphs, temporal graphs, in which the underlying sets of vertices and edges of the graph are known in advance, and the temporal properties are described using a time-labeling function, indicating for each edge in the graph the time points in which it can be used in a path.
Specifically, we use the following definition from \cite{KeKlKu02}:

\begin{definition}[Temporal graph \cite{KeKlKu02}]
A \myemph{temporal graph} is a pair $(G,\lambda)$, where $G = (V,E)$ is a graph and $\lambda:E\to2^\mathbb{N}$ is a \myemph{time-labeling function} (or \emph{labeling function} for short) which assigns to every edge of $G$ a set of discrete time labels.
\end{definition}

This definition can be used to model the following problem: assume that we are given a set of distribution centers, some of which have roads between them.
Neighboring distribution centers can exchange packages in the following manner: two distribution centers send delivery trucks towards each other.
The trucks meet in the middle of the road, exchange all the packages they carry, and return to their respective distribution centers.
A truck which starts its drive at time $t$ is able to transfer packages which were initially placed in its distribution center, and packages which arrived to its distribution center from other distribution centers before time $t$.
In \cite{KMMS24} the following definition is used to formalize this type of tours:

\begin{definition}[Temporal path \cite{KMMS24}]
A \myemph{temporal path} in a temporal graph $(G,\lambda)$ is a sequence of $m$ pairs $(e_1,t_1),...,(e_m, t_m)$ such that:
\begin{itemize}
    \item $(e_1,...,e_m)$ is a sequence of edges forming a path in $G$.
    \item For every $i \in [m]$, $t_i \in \lambda(e_i)$.
    \item For every integer $i \in [2, m]$, $t_{i-1} + 1 \leq t_{i}$, i.e. the edge $e_{i-1}$ is traversed before the edge $e_{i}$.
\end{itemize}
We say that a temporal graph is \myemph{temporally connected} if there is a temporal path between any two vertices.
\end{definition}

Assuming that all the distances between distribution centers are the same, and that each distribution center needs to send a package to every other distribution center, in \cite{KMMS24} the following questions are asked: how can we transfer all the packages to their respective destinations, using the least amount of total driving time?
How can this task be accomplished if we require that all the packages arrive to their destinations before a given time point?
In order to formally describe this problem, we use the following notation with regard to a labeling function $\lambda$, also used in \cite{CDO25}: $|\lambda|=\sum_{e\in E}|\lambda(e)|$ is the \myemph{weight} of $\lambda$, and $L_\lambda=\max_{e\in E}\max_{t\in \lambda(e)}t$ is the \myemph{maximal age} of $\lambda$.
We are now ready to formally define the problems formalizing the questions asked above:

\begin{definition}[Minimum (Aged) Labeling \cite{KMMS24, CDO25}]
Consider a graph $G=(V,E)$.
In the \myemph{Minimum Labeling} (ML) problem, we are required to provide a labeling $\lambda$ such that $(G,\lambda)$ is temporally connected and $|\lambda|$ is minimal.
In the \myemph{Minimum Aged Labeling} (MAL) problem we are provided an additional age parameter $\age$ and we are required to provide a labeling  $\lambda$ such that $(G,\lambda)$ is temporally connected, $L_\lambda \leq \age$, and $|\lambda|$ is minimal.
\end{definition}

Assuming that the graph is equipped with a weight function $w:E\to\mathbb{N}$, there are two natural approaches to extend ML and MAL so they take into account the weights of the graph.
In the first approach, the definition of temporal connectivity remains the same but the definition for the cost of a labeling is adjusted to $|\lambda|=\sum_{e \in E}|\lambda(e)|w(e)$ so the cost of utilizing an edge is equal to its weight.
In the second approach, we use the weights as distances in the graph.
To do so, we use a definition for temporal connectivity which takes into account graph's weight function - if an edge $e$ is included in a path, the next edge in the path can't be traversed before $w(e)$ time units have passed.
In this paper we focus on the second approach, but some of our results and structural insights hold when defining the problems using the first approach as well.

For readability purposes, whenever we refer to a weighted graph $G$ we assume that such a weight function $w:E\to\mathbb{N}$ is provided, even if it is not stated explicitly.
The generalized definition for temporal connectivity which we use is as follows:


\begin{definition}[Temporal path in weighted graph]
A temporal path in a weighted temporal graph $(G,\lambda)$ is a sequence of pairs $(e_1,t_1),...,(e_m, t_m)$ such that:
\begin{itemize}
    \item $(e_1,...,e_m)$ is a sequence of edges forming a path in $G$.
    \item For every $i\in [m]$, $t_i \in \lambda(e_i)$.
    \item For every integer $i \in [2,m]$, $t_{i-1} + w(e_i)\leq t_i$.
\end{itemize}
We say that a temporal graph is \myemph{temporally connected} if there is a temporal path between any two vertices.
\end{definition}

Our definition for the labeling function $\lambda$ and for $L_\lambda$ remain the same as in the unweighted case.
We change the definition of the weight of $\lambda$ as in the first approach to introducing weights, to reflect the weights of the edges, to $|\lambda| = \sum_{e\in E}|\lambda(e)|w(e)$.

Notice that by using $w(e) = 1$ for any $e \in E$ we obtain the definitions for unweighted temporal graphs.
We note that if an edge is labeled at time $t$, a path using this temporal edge \emph{finishes} traversing through the edge at time $t$.
This also complies with the unweighted case: as an example, a temporal path $(e_1,1),(e_1,2),(e_1,3)$ is of length $3$ and \emph{finishes} at time $3$.

While in other definitions for weighted temporal graphs the weight of an edge might change over time, in this model it is assumed that the cost of traversing an edge is constant.
We are now ready to formally define the problems considered in the paper:

\begin{definition}[Weighted Minimum (Aged) Labeling]
Consider a weighted graph $G=(V,E)$.
In the \myemph{Weighted Minimum Labeling} (WML) problem, we are required to provide a labeling $\lambda$ such that $(G,\lambda)$ is temporally connected and $|\lambda|$ is minimal.
In the \myemph{Weighted Minimum Aged Labeling} (WMAL) problem we are provided an additional age parameter $\age$ and we are required to provide a labeling  $\lambda$ such that $(G,\lambda)$ is temporally connected, $L_\lambda \leq \age$, and $|\lambda|$ is minimal.
\end{definition}

\subsection{Related  work}
MAL and ML were recently studied by Klobas et. al. \cite{KMMS24} and Carnevale et. al. \cite{CDO25}.
ML admits a polynomial time algorithm \cite{KMMS24}, and the optimal solution is characterized in the following Lemma:
\begin{lemma}[Theorem 5 \cite{KMMS24}]\label{lem:ml-opt}
Let $G$ be an unweighted graph and let $\lambopt$ be an optimal solution to ML on $G$.
\begin{itemize}
    \item If $G$ contains a cycle of length $4$, $|\lambopt| = 2n - 4$.
    \item If $G$ doesn't contain a cycle of length $4$, $|\lambopt| = 2n - 3$.
\end{itemize}
\end{lemma}

MAL was shown to be NP-hard in \cite{KMMS24}, and in \cite{CDO25} it was shown that it is hard to approximate MAL:
\begin{theorem}[\cite{CDO25}]\label{thm:lower-bounds}
$ $
\begin{itemize}
    \item There is no $O(\log n)$-factor approximation algorithm for MAL even for the case of $\age = \diam(G) = 2$ unless $P = NP$.
    \item There is no $2^{\log^{1-\delta}n}$-approximation algorithm for MAL even for a constant $\age = \diam(G) \geq 3$ unless $NP \subseteq DTIME(2^{polylog(n)})$.
\end{itemize}
\end{theorem}

\cite{KMMS24} proved that every graph admits a connected labeling with age $\diam(G)$ and weight $O(n^2)$, and by Lemma~\ref{lem:ml-opt} this implies an $O(n)$-approximation factor nearly matching the second hardness result from Theorem~\ref{thm:lower-bounds}.
Most of the positive results in \cite{CDO25} were obtained through a two-way reduction between MAL and \myemph{Diameter Constrained Spanning Subgraph} (DCSS), a problem in which the input is a graph $G$ and a parameter $\age$, and we are required to provide a subgraph $H$ of $G$ which spans it, has diameter at most $\age$ and uses a minimal number of edges.
A similar problem to DCSS was first presented in \cite{EP01}, and a list of papers solving generalized versions of DCSS can be found in \cite{CDO25}.
The reduction from MAL to DCSS adds a factor of $O(\diam(G))$ to the cost of the solution, but DCSS is a complex problem which for many cases admits only $f(n)$-approximation factor algorithms.
The results in \cite{CDO25} include $O(\diam(G)n^p)$ factor approximations for $a \geq diam(G) + C$, for some pairs of $p \in (0,1)$ and $C \in \mathbb{N}$.
Another set of results assumes that $\age \geq C\diam(G)$ where $C \in (1,2)$.
These results are summarized in Table~\ref{tab:approx} in Appendix~\ref{app:cdo-results}.
\cite{CDO25} also includes approximation algorithms with constant additive error for cases in which $\age$ is at least twice the radius of the graph, where the radius of a graph is the minimal radius of a ball in the graph containing all of the graph's vertices.

\subsection{Our results}

\begin{table}[t]
\centering
\begin{tabular}{|c|c|c|c|}
\hline
\multicolumn{1}{|c|}{Problem}   & \multicolumn{1}{c|}{Graph type} & \multicolumn{1}{c|}{Approx. ratio}  & Ref. \\ \hline
WMAL & \multirow{2}{*}{General} & \multirow{2}{*}{2} & \multirow{2}{*}{Theorem~\ref{thm:main-result}}\\ 
$\age \geq \diam(MST(G))$ &  & & \\ 
\hline
WMAL & \multirow{2}{*}{$\ddim(G)=\ddim$} & \multirow{2}{*}{$\left(\frac{1}{\eps}\right)^{O(\ddim)}$} & \multirow{2}{*}{Theorem~\ref{thm:main-doubling}} \\
$\age = (1+\eps)\diam(G)$ &  & &  \\ \hline
MAL & \multirow{2}{*}{Cycle} & \multirow{2}{*}{$O(1)$} & \multirow{2}{*}{Theorem~\ref{thm:mal-cycle}}\\ 
$\age > \diam(G)$ &  & & \\ \hline

WML  & Cactus  & Exact & Theorem~\ref{thm:cactus}\\ \hline
\end{tabular}
\caption{Summary of the paper's results.
}
\end{table}

Our first result is for WMAL, and is defined with respect to the minimal spanning tree of $G$, denoted by $MST(G)$.
It holds for general weighted graphs, and generalizes the algorithms for unweighted graphs presented in \cite{CDO25} for the case in which $\age$ is at least the radius of the graph:

\begin{theorem}\label{thm:main-result}
Let $(G,\age)$ be an instance of WMAL. If $\age \geq \diam(MST(G))$, WMAL admits a polynimial-time $2$-factor approximation.
\end{theorem}

Our second result is an approximation algorithm for WMAL in graphs with bounded doubling dimensions (this includes graphs which are induced by points from $\mathbb{R}^{\ddim}$ equipped with the $\ell_p$ metric).
In Section~\ref{sec:preliminaries} we give a formal definition for the doubling dimension.
The result described in the following theorem:

\begin{theorem}\label{thm:main-doubling}
Let $G$ be a graph with doubling dimension $\ddim$ and let $\eps \in (0,1)$.
WMAL on $G$ with $\age = (1+\eps)\diam(G)$ can be approximated within a factor of $\left(\frac{1}{\eps}\right)^{O(\ddim)}$ in polynomial time.
\end{theorem}

For a fixed $\eps$ and fixed doubling dimension, this yields a constant factor approximation.
When $\ddim = o(\log n)$, this result asymptotically improves the results of \cite{CDO25} which assume that $\age \geq C\diam(G)$ for some constant $C \in (1,2)$.
The improved results are listed in Table~\ref{tab:approx} which appears in Appendix~\ref{app:cdo-results}.
For any $\delta \in (0,1)$, unless $NP \subseteq DTIME(2^{polylog(n)})$ there is no $\left(\frac{1}{\eps}\right)^{\ddim^{1-\delta}}$-approximation algorithm for MAL, due to the fact that the second bound from Theorem~\ref{thm:lower-bounds} holds also for graphs with constant diameter and since the doubling dimension of the hard-instance graphs is $O(\log n)$,
hence by choosing $\eps$ to be a small enough constant we will obtain a contradiction.
This implies that our result for doubling metrics is nearly tight.

Our third result concerns the problem of calculating or characterizing the cost of an optimal solution to $MAL(C_n,\age)$ where $C_n$ is an $n$-vertex cycle.
Cycle graphs are the most basic family of graphs for which it is known that a connected labeling of a graph in the family with age equal to its diameter requires a number of labels which isn't linear in the size of the graph.
In fact, it is shown in \cite{KMMS24} that a quadratic amount of labels is required in this case.
We believe that our result can be useful in solving MAL in broader classes of graphs.
The theorem, which is proven in Section~\ref{sec:mal-cycle}, is as follows:
\begin{theorem}\label{thm:mal-cycle}
Let $C_n$ be an $n$-vertex cycle, and denote $\Delta = \diam(C_n)$.
Let $\lambda^\star$ be an optimal solution for $MAL(C_n,\age)$.
If $\age \in [\Delta + 1, 2\Delta - 1]$, then $|\lambda^\star| = \Theta(\frac{n\cdot \age}{\age - \Delta})$.
Moreover, it is possible to compute in polynomial time a labeling $\lambda$ with $L_\lambda \leq \age$ and $|\lambda| = \Theta(\frac{n\cdot \age}{\age - \Delta})$, providing a constant factor approximation for $MAL(C_n,\age)$.
\end{theorem}

Our last result is an exact algorithm for WML on cactus graphs, presented in Section~\ref{sec:wml-cactus}:

\begin{theorem}\label{thm:cactus}
There is an exact algorithm for WML on cactus graphs.
\end{theorem}

In order to describe this algorithm we first develop algorithms for weighted trees and for weighted cycle graphs, utilizing properties of the unweighted problem.
While in the unweighted problem it is never beneficial to use more than two labels for the same edge, we show that in the weighted case even in cycles it is sometimes beneficial to use three labels on edges with low weights.
Our analysis includes an exact characterization of the weight of the optimal solution in trees and cycles.
We combine our tree and cycle algorithms with a decomposition of the cactus graph to trees and cycles to provide our full algorithm.

As stated in the introduction, some of our results and algorithms hold not only when using our definition for WML and WMAL, but also when using the alternative definition in which the temporal connectivity is defined as in the unweighted case, and only the cost is augmented.
Theorem~\ref{thm:main-result}, Theorem~\ref{thm:cactus} and the technical ideas presented below all still hold under this definition, when the distances in the graph are defined to be the hop- distances.
The proofs for this case are omitted since they are very similar in structure to the presented proofs.

\subsection{Technical components}

\subsubsection{Algorithm for WMAL in trees.}
It is a known practice to construct a time labeling for a graph $G$ through a time labeling of a spanning tree $T \subseteq G$.
In \cite{KMMS24,CDO25,CSS24} such algorithms are applied for the case of $\age \geq 2R(G)$, by picking $T$ to be a shortest path tree rooted at a central vertex, relying on its radius being bounded by $R(G)$.
The weight of the labeling provided by these algorithms is bounded by $2w(T)$.
We provide a tighter construction, which for any tree $T$ provides a labeling $\lambda$ with $L_\lambda = \diam(T) \leq 2R(T)$ with the same weight bound of $2w(T)$.
This result is complementary to a result from \cite{KMMS24} providing an exact algorithm for MAL on directed acyclic graphs for any $\age \geq \diam(G)$.
The theorem, which is proven in Section~\ref{sec:tree}, is as follows:

\begin{theorem}\label{thm:tree-alg}
Given a tree $T$, there is a polynomial time algorithm which computes a labeling $\lambda$ such that:
\begin{itemize}
    \item \textbf{Connectivity:} $(T,\lambda)$ is temporally connected.
    \item \textbf{Weight:} $|\lambda| \leq 2w(T)$ .
    \item \textbf{Age:} $L_\lambda = \diam(T)$.
\end{itemize}
\end{theorem}

Theorem~\ref{thm:main-result} is obtained by combining this algorithm with the following observation, which is a relaxed version of Lemma~\ref{lem:ml-opt} which applies to weighted graphs as well:

\begin{observation}\label{obs:mst}
Let $(G,\lambda)$ be a temporally connected temporal graph. The set of edges utilized by $\lambda$, $\{e\in E|\lambda(e)\neq \emptyset\}$, spans $G$, hence the weight of $|\lambda| \geq w(MST(G))$.
\end{observation}
In Section~\ref{sec:wml} we show tight lower bounds for $|\lambda|$ in trees, cycles and cactus graphs, but this simple lower bound is sufficient for the needs of our approximation algorithms.
Theorem~\ref{thm:main-result} is a direct corollary of the tree algorithm and Observation~\ref{obs:mst}.

\subsubsection{$\Delta$-bounded subtree cover}
The proofs for Theorems~\ref{thm:main-doubling} and~\ref{thm:mal-cycle} rely on a combination of the algorithm for trees with the following novel notion:

\begin{definition}[$\Delta$-bounded subtree cover]
Given a graph $G$, a \myemph{$\Delta$-bounded spanning tree cover} of $G$ is a set of trees $\mathcal{T}$, such that:
\begin{itemize}
    \item Every tree $T \in \mathcal{T}$ is a subgraph of $G$.
    \item For every $T \in \mathcal{T}$, $\diam(T) \leq \Delta$.
    \item For every pair of vertices $x,y \in X$, there is a tree $T \in \mathcal{T}$ such that $x,y \in T$.
\end{itemize}
The \myemph{size} of the cover is $|\mathcal{T}|$, and the \myemph{weight} of the cover is $\sum_{T\in\mathcal{T}}w(T)$.
The \myemph{lightness} of $\mathcal{T}$ is the ratio between its weight and $w(MST(G))$.
\end{definition}

By applying the tree algorithm for every tree in a $\Delta$-bounded subtree cover and aggregating all the results into a single labeling function, we obtain a connected labeling of the graph, hence we have the following corollary:

\begin{corollary}\label{cor:tree-cover}
Let $\mathcal{T}$ be an $\age$-bounded subtree cover of a graph $G$ with size $poly(n)$ and let $W = \sum_{T\in\mathcal{T}}w(T)$ be its total weight.
There is a polynomial time algorithm providing a labeling $\lambda$ such that $(G,\lambda)$ is temporally connected, $L_\lambda \leq \age$, $|\lambda| \leq 2W$.
By Observation~\ref{obs:mst}, if $\mathcal{T}$ has lightness $S$, $\lambda$ is a $2S$-approximation for $MAL(G,\age)$.
\end{corollary}

In Section~\ref{sec:cover}, we prove the following theorem, completing the proof of Theorem~\ref{thm:main-doubling}:
\begin{theorem}\label{thm:subtree-cover}
Let $G$ be a graph with doubling dimension $\ddim$, then for any $\eps > 0$ there is a $(1+\eps)\diam(G)$-bounded subtree cover with size $\left(\frac{1}{\eps}\right)^{O(\ddim)}$, where each tree has weight $\leq O\left(\frac{1}{\eps}\right)w(MST(G))$.
As a result, $\mathcal{T}$ has lightness $\left(\frac{1}{\eps}\right)^{O(\ddim)}$.
\end{theorem}

\section{Preliminaries and notations}\label{sec:preliminaries}
\textbf{Graph notations.}
With the context of a graph $G$, we denote by $V$ its vertices, by $E$ its edges, and by $n$ the number of its vertices.
For simplicity's sake we consider only graphs with integer weights, hence we are provided with a weight function $w:E\to \mathbb{N}$.
For any subset $E' \subseteq E$ we denote $w(E') = \sum_{e\in E'}w(e)$.
For any subgraph $G'\subseteq G$ with $G'=(V',E')$ we denote $w(G')=w(E')$.
Given two vertices $u,v \in V$ we denote by $d(u,v)$ the length of the shortest path between $u$ and $v$ in $G$.
Given a vertex $u \in V$ and a set $V' \subseteq V$, we denote $d(u,V') = \min_{v\in V'}d(u,v)$.
We denote $\diam(G) = \max_{u,v\in G}d(u,v)$.
We use the notion of \myemph{eccentricity}, which was also found useful in \cite{CDO25}: the eccentricity of a vertex $v$ in $G$ is the maximal distance from $v$ to any other vertex in $G$, or formally $\ecc(G, v) = \max_{u\in V\setminus\{v\}}d(u,v)$.
The \myemph{radius} of $G$ is $R(G) = \min_{v\in G}\ecc(G,v)$.
A \emph{ball} in the graph with center $u$ and radius $r$, denoted $B(u,r)$, is the set $\{v\in V|d(u,v) \leq r\}$.

\textbf{Doubling dimension and nets.}
Given $\eps > 0$, an $\eps$-net of a graph is a subset $N \subseteq G$ such that for any $x,y \in N$, $d(x,y) > \eps$, and for every $x \in G$ there is a point $y \in N$ such that $d(x,y) \leq \eps$.
A graph $G$ has doubling dimension $\ddim$ if for any $r > 0$ and $x \in G$, the ball $B(x,r)$ can be covered by $2^{\ddim}$ balls of radius $\frac{r}{2}$.
As a result, for any $\eps > 0$ we can compute in time $2^{O(d)}n\log n$ an $\eps$-net of any ball $B(x,r) \subseteq G$ with size $\leq \left(\frac{1}{\eps}\right)^{O(\ddim)}$ \cite{HM06,CG06}.
We note that for any graph, $\ddim \leq \lceil\log n\rceil$.
$\ell_p^D$ metrics have doubling dimension $\ddim=O(D)$, hence our results specifically include graphs with edge lengths induced by $\ell_p$ metrics.

\textbf{Utilization.}
The following properties will help us characterize the optimal solution of WML through properties of the optimal solution of ML:

\begin{definition}[Utilization]
$ $

\begin{itemize}
\item The \myemph{utilization} of an edge $e$ in a labeling $\lambda$ is $|\lambda(e)|$.
\item The \myemph{total utilization} of $\lambda$ is $|\lambda|_U = \sum_{e\in E}|\lambda(e)|$.
\item The \myemph{utilized edges} of $\lambda$ are $E(\lambda) = \{e\in E|\lambda(e) \neq \emptyset\}$.
\end{itemize}
\end{definition}

\textbf{Labeling construction.}
Let $\lambda$ be a labeling.
When constructing and analyzing labeling functions we find the following operations useful:
\begin{itemize}
    \item \myemph{Adding a label} $t$ to an edge $e$ means replacing $\lambda(e)$ with $\lambda(e)\cup\{t\}$.
    \item \myemph{Adding a path} $e_1,...,e_m$ at time $t$ means adding the label $t + \sum_{j=1}^{j = i -1}w(e_j)$ to $\lambda(e_i)$ for any $i \in [m]$.
\end{itemize}

\section{An algorithm for WMAL on trees}\label{sec:tree}
In this section we prove Theorem~\ref{thm:tree-alg}.
Our algorithm is as follows:
First, we initialize an empty labeling $\lambda_1$, i.e. for every $e \in E$ $\lambda_1(e) = \emptyset$.
Then, we pick two vertices $u^\star,v^\star \in T$ such that $d(u^\star,v^\star) = \diam(T)$ and initialize a set of \emph{covered vertices} $A_1 = \{u^\star\}$.
Beginning at $i = 1$ and as long as $A_i \neq V$ we pick a vertex $v_i \in V \setminus A_i$ such that $d(v_i,A_i)$ is maximal.
Consider the shortest path $e_1,...,e_m$ from $v_i$ to $A_i$.
We create $\lambda_{i+1}$ by adding to $\lambda_i$ two paths: $e_1,...,e_m$ at time $0$ and $e_m,...,e_1$ at time $\diam(T) - d(v_i,A_i)$.
We say that $e_1,...,e_m$ is the \myemph{out path} of $v_i$, and that $e_m,...,e_1$ is the \myemph{in path} of $v_i$.
Afterwards, we set $A_{i+1}$ to include the vertices of $A_i$, along with the end points of the edges $e_1,...,e_m$.

The run time of the algorithm is clearly $poly(n)$. The age requirement from Theorem~\ref{thm:tree-alg} is satisfied by the construction, and the weight requirement holds since every edge in $T$ is included in one in path and one out path.
We are only left with proving the connectivity requirement.
We denote $T_i =(A_i,E(\lambda_i))$.
Since the tree obtained in the last iteration is $T$ itself, and since $(T_1,\lambda_1)$ is temporally connected, it is enough to show the following inductive claim:

\begin{lemma}\label{lem:wml-tree-alg-connectivity}
If $(T_i,\lambda_i)$ is temporally connected, so is $(T_{i+1},\lambda_{i+1})$.
\end{lemma}
\begin{proof}

If $i = 1$,  $T_2$ is a path graph with temporal paths going from each leaf to the other leaf, and the claim holds by the construction.
Assume that $i > 1$.
To prove this claim it is enough to show that very leaf in $T_i$ has a temporal path to and from $v_i$ in $\lambda_{i+1}$, because for any non-leaf vertex there is a leaf such that a path between the leaf and $v_i$ must go through the vertex.
The connectivity between all the other leaves is guaranteed since $(T_i,\lambda_i)$ is temporally connected.
We denote by $u \in A_i$ the closest vertex to $v_i$ in $A_i$, i.e. the vertex such that $d(v_i,u) = d(v_i,A_i)$.
Recall that $A_1=\set{u^\star},v_1=v^\star$ and $d(u^\star,v^\star) = \diam(T)$.
$u \neq u^\star$, or else by concatenating the path from $v_i$ to $u^\star$ with the path from $u^\star$ to $v^\star$ we obtain $d(u,v^\star) > \diam(T)$, and this is a contradiction.
Since $u \in A_i\setminus A_1$, there is some maximal $j$ such that $u \notin A_j$.
Now, we observe that $u$ isn't a leaf in $T_i$, since this will imply that $u = v_j$, and $d(v_i,A_j) = d(v_i,v_j)+d(v_j,A_j) > d(v_j,A_j)$, contradicting the choice of $v_j$.
We also note that by the choice of $v_j$, $d(v_j,u) \geq d(v_i,u)$.
Let $z$ be a leaf in $T_i$.
There are two cases, illustrated in Figure~\ref{fig:connectivity-diagram}.

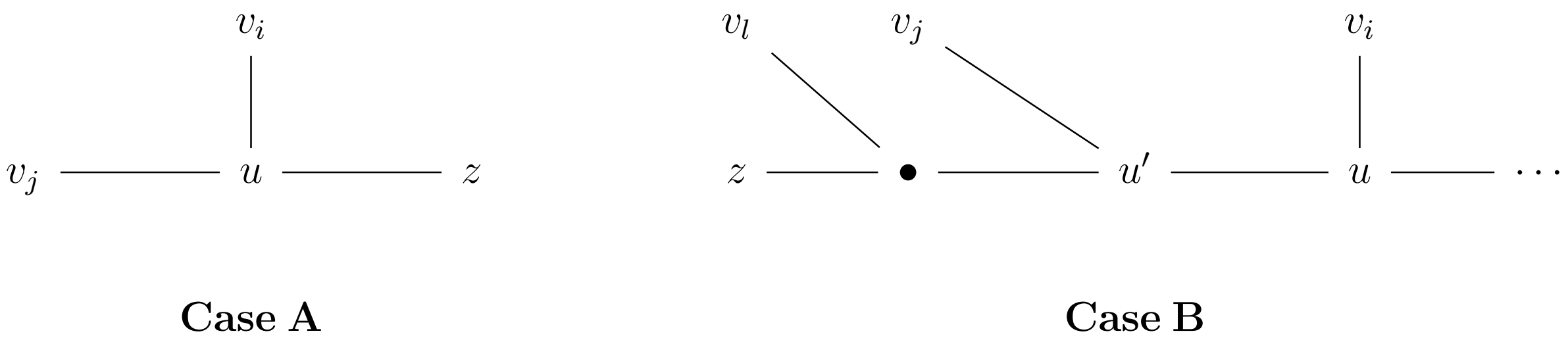
\begin{figure}
    \centering
    \begin{tikzcd}
	& v_i &&& {v_l} & {v_j} && v_i \\
	{v_j} & u & z && z & \bullet & u' & u & \cdots \\
        & \bf{Case\ A} & & & & & \bf{Case\ B} & &
	\arrow[no head, from=1-2, to=2-2]
	\arrow[no head, from=1-5, to=2-6]
	\arrow[no head, from=1-6, to=2-7]
	\arrow[no head, from=2-1, to=2-2]
	\arrow[no head, from=2-2, to=2-3]
	\arrow[no head, from=2-5, to=2-6]
	\arrow[no head, from=2-7, to=2-6]
	\arrow[no head, from=2-7, to=2-8]
	\arrow[no head, from=2-8, to=1-8]
	\arrow[no head, from=2-8, to=2-9]
    \end{tikzcd}
    \caption{Cases \textbf{A} and \textbf{B} in the connectivity proof of Lemma~\ref{lem:wml-tree-alg-connectivity}. Each edge in the diagram represents a path in the tree.}
    \label{fig:connectivity-diagram}
\end{figure}

\textbf{Case A.}  either $v_j = z$ or $v_j \neq v_i$ and the path from $v_j$ to $z$ in $T$ includes $u$.
\begin{itemize}
    \item \textbf{$z \to v_i$:} Since $L_{\lambda_i} = \diam(T)$ a path from $z$ to $v_j$ goes through $u$ at time $\leq \diam(T)-d(v_j,u)$. since $d(v_i,u) \leq d(v_j,u)$, the path from $z$ to $u$ can be concatenated with the in path of $v_i$ in order to connect $z$ to $v_i$.
    \item \textbf{$v_i \to z$:} By the construction, there is a temporal path from $v_i$ to $u$ which ends at label $d(v_i,u)$, and the path from $v_j$ to $z$ gets to $u$ at time $d(v_j,u) \geq d(v_i,u)$. As a result the out path of $v_i$ can be concatenated with a path from $u$ to $z$ in order to connect $v_i$ to $z$
\end{itemize}

\textbf{Case B.} $v_j \neq z$, and path from $v_j$ to $z$ in $T$ doesn't include $u$.
\begin{itemize}
    \item \textbf{$z \to v_i$:}
    By the induction's assumption, there is a temporal path from $z$ to $v_j$  which ends at time $\leq \diam(T)$.
    By the construction, this path reaches $u$ by the time $T-d(v,v_j)$.
    Since $v_j$ was chosen before $v_i$, $d(v_k,u) \geq d(v_i,u)$, hence the path from $z$ to $u$ can be concatenated with the in path of $u_i$ to obtain a temporal path from $z$ to $u_i$.
    \item \textbf{$v_i \to z$}: There is an edge in the path from $u$ to $z$ which isn't a part of the path from $u$ to $v_j$. Denote by $u'$ the last vertex of the path from $u$ to $z$ which is also a part of the path from $u$ to $v_j$, and by $e$ the first edge on the path from $u'$ to $z$.
    Since the edge $e$ isn't in the path from $v_i$ to $u$, it was added in one of the previous steps.
    Since we begin with $T_1$ which contains no edges, there is a maximal $l < i$ such that $e \notin T_l$. Let $v_l$ be the vertex chosen at step $l$.
    $d(v_l,u') \leq d(v_j,u')$, otherwise $u'$ would have been added at step $l$ and not at step $j$.  
    By the construction, $\lambda_{l+1}(e)=\{d(v_l,u'), \diam(T)-d(v_l,u')\}$.
    Since $(T_i,\lambda_i)$ is temporally connected there is a temporal path from $v_j$ to $z$, and this path must go through $e$ at time $> d(v_j,u') \geq d(v_l,u')$, so it utilizes the label $\diam(T)-d(v_l,u')$.
    The out path of $v_i$ can be concatenated with the part of the path of $v_j$ which goes from $u$ to $u'$, and with any path from $u'$ to $z$ utilizing the edge $e$ at time $\diam(T)-d(v_l,u')$, and hence there is a temporal path from $v_i$ to $z$.
\end{itemize}    
\end{proof}

\section{$\Delta$-bounded subtree covers in doubling metrics}\label{sec:cover}

In this section we provide a proof for Theorem~\ref{thm:subtree-cover}.
Our proof will require the following notation:
\begin{definition}
Let $G$ be a graph and let $T$ be a spanning tree of $G$ with a root $v$.
$T$ is an \myemph{$(\alpha,\beta)$-shallow light tree} (or SLT for short) if for any $u \in G$, the distance from $v$ to $u$ in $T$ is at most $\alpha d(u,v)$, and $w(T)\leq \beta(MST(G))$.
\end{definition}

In \cite{ABP90,KRY95} the following result appears:
\begin{theorem}[\cite{ABP90,KRY95}]\label{thm:slt}
For any graph $G$ and any $\eps > 0$, a $((1+\eps),O(1/\eps))$-SLT of $G$ can be computed in polynomial time.
\end{theorem}

We begin with the following lemma:
\begin{lemma}\label{lem:bounded-span}
Given a graph $G=(V,E)$, for any $r > 0$ $x,y \in G$ and a parameter $\eps > 0$, there is a subtree of $G$, denoted $T$, such that:
\begin{itemize}
    \item \textbf{Span}: $T$ spans $B(x,r)\cup B(y,r)$.
    \item \textbf{Diameter}: $\diam(T) \leq (1+\eps)(d(x,y)+2r)$.
    \item \textbf{Weight}: $w(T) \leq O\left(\frac{1}{\eps}\right)w(MST)$.
\end{itemize}
\end{lemma}
\begin{proof}

\begin{figure}[htp]
\centering
\fbox{
\begin{tikzpicture}[
    vertex/.style={circle, draw, fill=blue!20, minimum size=6mm, inner sep=0pt},
    newmidpoint/.style={circle, draw, fill=red!40, minimum size=6mm, inner sep=0pt, font=\bfseries},
    pathnode/.style={circle, draw, fill=green!20, minimum size=6mm, inner sep=0pt},
    ballnode/.style={circle, draw, fill=gray!20, minimum size=3mm, inner sep=0pt},
    originaledge/.style={draw, thick, gray},
    newedge/.style={draw, thick, red!80!black, {Stealth}-{Stealth}},
    distanceline/.style={draw, densely dashed, gray, shorten >=2pt, shorten <=2pt},
    labelnode/.style={above, font=\small},
    missingnode/.style={above, opacity=0, font=\small},
    weightlabel/.style={below, font=\small},scale=0.75
]

    \coordinate (x) at (-3, 0);
    \coordinate (z) at (-1, 0);
    \coordinate (w) at (1, 0);
    \coordinate (y) at (3, 0);
    \coordinate (vstar_new) at (0, 1.5); 

    \coordinate (nx1) at (-3.8, 0.75);
    \coordinate (nx2) at (-4, 0);
    \coordinate (nx3) at (-3.8, -0.75);
    \coordinate (ny1) at (3.8, 0.75);
    \coordinate (ny2) at (4, 0);
    \coordinate (ny3) at (3.8, -0.75);
    \node[ballnode] (Nx1) at (nx1) {};
    \node[ballnode] (Nx2) at (nx2) {};
    \node[ballnode] (Nx3) at (nx3) {};
    \node[ballnode] (Ny1) at (ny1) {};
    \node[ballnode] (Ny2) at (ny2) {};
    \node[ballnode] (Ny3) at (ny3) {};
    \node[missingnode] (vstarNew) at (vstar_new) {};

    \node[vertex] (X) at (x) {$x$};
    \node[pathnode] (Z) at (z) {$z_x$};
    \node[pathnode] (W) at (w) {$z_y$};
    \node[vertex] (Y) at (y) {$y$};

    \draw[originaledge] (X) -- (Z);
    \draw[originaledge, very thick, black!50] (Z) -- (W) node[midway, below] {}; 
    \draw[originaledge] (W) -- (Y);

    \draw[originaledge] (X) -- (Z);
    \draw[originaledge] (Y) -- (W);

    \draw[originaledge] (X) -- (Nx1);
    \draw[originaledge] (X) -- (Nx2);
    \draw[originaledge] (X) -- (Nx3);
    \draw[originaledge] (Nx2) -- (Nx3);
    \draw[originaledge] (Y) -- (Ny1);
    \draw[originaledge] (Y) -- (Ny2);
    \draw[originaledge] (Y) -- (Ny3);

    \draw[distanceline] (X) -- (Z);

    \node[labelnode, yshift=5mm] at ($(X)!0.5!(W)$) {};

    \node[above, yshift=5mm] at ($(X)!0.5!(Y)$) {};

    \draw[distanceline] (Z) -- (W) node[midway, above] {};

    \node[align=center, font=\small, text width=5cm] at (0, -1.5) {
        \textbf{A}
    };

\end{tikzpicture}
}
\fbox{
\begin{tikzpicture}[
    vertex/.style={circle, draw, fill=blue!20, minimum size=6mm, inner sep=0pt},
    newmidpoint/.style={circle, draw, fill=red!40, minimum size=6mm, inner sep=0pt, font=\bfseries},
    pathnode/.style={circle, draw, fill=green!20, minimum size=6mm, inner sep=0pt},
    originaledge/.style={draw, thick, gray},
    newedge/.style={draw, thick, red!80!black, {Stealth}-{Stealth}},
    distanceline/.style={draw, densely dashed, gray, shorten >=2pt, shorten <=2pt},
    labelnode/.style={above, font=\small},
    weightlabel/.style={below, font=\small},scale=0.75,
    ballnode/.style={circle, draw, fill=gray!20, minimum size=3mm, inner sep=0pt}
]

    \coordinate (x) at (-3, 0);
    \coordinate (z) at (-1, 0);
    \coordinate (w) at (1, 0);
    \coordinate (y) at (3, 0);
    \coordinate (vstar_new) at (0, 1.5); 

    \coordinate (nx1) at (-3.8, 0.75);
    \coordinate (nx2) at (-4, 0);
    \coordinate (nx3) at (-3.8, -0.75);
    \coordinate (ny1) at (3.8, 0.75);
    \coordinate (ny2) at (4, 0);
    \coordinate (ny3) at (3.8, -0.75);
    \node[ballnode] (Nx1) at (nx1) {};
    \node[ballnode] (Nx2) at (nx2) {};
    \node[ballnode] (Nx3) at (nx3) {};
    \node[ballnode] (Ny1) at (ny1) {};
    \node[ballnode] (Ny2) at (ny2) {};
    \node[ballnode] (Ny3) at (ny3) {};

    \node[vertex] (X) at (x) {$x$};
    \node[pathnode] (Z) at (z) {$z_x$};
    \node[pathnode] (W) at (w) {$z_y$};
    \node[vertex] (Y) at (y) {$y$};
    \node[newmidpoint] (VstarNew) at (vstar_new) {$v^\star$};

    \draw[originaledge] (X) -- (Nx1);
    \draw[originaledge] (X) -- (Nx2);
    \draw[originaledge] (X) -- (Nx3);
    \draw[originaledge] (Nx2) -- (Nx3);
    \draw[originaledge] (Y) -- (Ny1);
    \draw[originaledge] (Y) -- (Ny2);
    \draw[originaledge] (Y) -- (Ny3);

    \draw[originaledge] (X) -- (Z);
    \draw[originaledge] (W) -- (Y);

    \draw[distanceline] (X) -- (Z);

    \node[labelnode, yshift=5mm] at ($(X)!0.5!(W)$) {};

    \node[above, yshift=5mm] at ($(X)!0.5!(Y)$) {};

    \draw[red, dashed, very thick] (Z) -- (W) node[midway, above] {};

    \draw[newedge] (Z) -- (VstarNew) node[midway, left] {};
    \draw[newedge] (VstarNew) -- (W) node[midway, right] {};

    \node[weightlabel] at ($(Z)!0.5!(VstarNew)$) {};
    \node[weightlabel] at ($(VstarNew)!0.5!(W)$) {};

    \node[align=center, font=\small, text width=5cm] at (0, -1.5) {
        \textbf{B}
    };

\end{tikzpicture}
}
\fbox{
\begin{tikzpicture}[
    vertex/.style={circle, draw, fill=blue!20, minimum size=6mm, inner sep=0pt},
    newmidpoint/.style={circle, draw, fill=red!40, minimum size=6mm, inner sep=0pt, font=\bfseries},
    pathnode/.style={circle, draw, fill=green!20, minimum size=6mm, inner sep=0pt},
    originaledge/.style={draw, thick, gray},
    treeedge/.style={draw, thick, green},
    newedge/.style={draw, thick, red!80!black, {Stealth}-{Stealth}},
    distanceline/.style={draw, densely dashed, gray, shorten >=2pt, shorten <=2pt},
    labelnode/.style={above, font=\small},
    weightlabel/.style={below, font=\small},scale=0.75,
    ballnode/.style={circle, draw, fill=gray!20, minimum size=3mm, inner sep=0pt}
]

    \coordinate (x) at (-3, 0);
    \coordinate (z) at (-1, 0);
    \coordinate (w) at (1, 0);
    \coordinate (y) at (3, 0);
    \coordinate (vstar_new) at (0, 1.5); 

    \coordinate (nx1) at (-3.8, 0.75);
    \coordinate (nx2) at (-4, 0);
    \coordinate (nx3) at (-3.8, -0.75);
    \coordinate (ny1) at (3.8, 0.75);
    \coordinate (ny2) at (4, 0);
    \coordinate (ny3) at (3.8, -0.75);
    \node[ballnode] (Nx1) at (nx1) {};
    \node[ballnode] (Nx2) at (nx2) {};
    \node[ballnode] (Nx3) at (nx3) {};
    \node[ballnode] (Ny1) at (ny1) {};
    \node[ballnode] (Ny2) at (ny2) {};
    \node[ballnode] (Ny3) at (ny3) {};

    \node[vertex] (X) at (x) {$x$};
    \node[pathnode] (Z) at (z) {$z_x$};
    \node[pathnode] (W) at (w) {$z_y$};
    \node[vertex] (Y) at (y) {$y$};
    \node[newmidpoint] (VstarNew) at (vstar_new) {$v^\star$};

    \draw[treeedge] (X) -- (Z);
    \draw[treeedge] (W) -- (Y);

    \node[labelnode, yshift=5mm] at ($(X)!0.5!(W)$) {};

    \node[above, yshift=5mm] at ($(X)!0.5!(Y)$) {};


    \draw[treeedge] (Z) -- (VstarNew) node[midway, left] {};
    \draw[treeedge] (VstarNew) -- (W) node[midway, right] {};

    \draw[treeedge] (X) -- (Nx1);
    \draw[treeedge] (X) -- (Nx3);
    \draw[treeedge] (Nx2) -- (Nx3);
    \draw[treeedge] (Y) -- (Ny1);
    \draw[treeedge] (Y) -- (Ny2);
    \draw[treeedge] (Y) -- (Ny3);
    
    \node[align=center, font=\small, text width=5cm] at (0, -1.5) {
        \textbf{C}
    };

\end{tikzpicture}
}
\fbox{
\begin{tikzpicture}[
    vertex/.style={circle, draw, fill=blue!20, minimum size=6mm, inner sep=0pt},
    newmidpoint/.style={circle, draw, fill=red!40, minimum size=6mm, inner sep=0pt, font=\bfseries},
    pathnode/.style={circle, draw, fill=green!20, minimum size=6mm, inner sep=0pt},
    originaledge/.style={draw, thick, gray},
    treeedge/.style={draw, thick, green},
    newedge/.style={draw, thick, red!80!black, {Stealth}-{Stealth}},
    distanceline/.style={draw, densely dashed, gray, shorten >=2pt, shorten <=2pt},
    labelnode/.style={above, font=\small},
    weightlabel/.style={below, font=\small},scale=0.75,
    ballnode/.style={circle, draw, fill=gray!20, minimum size=3mm, inner sep=0pt},
    missingnode/.style={above, opacity=0, font=\small},
]

    \coordinate (x) at (-3, 0);
    \coordinate (z) at (-1, 0);
    \coordinate (w) at (1, 0);
    \coordinate (y) at (3, 0);
    \coordinate (vstar_new) at (0, 1.5); 

    \coordinate (nx1) at (-3.8, 0.75);
    \coordinate (nx2) at (-4, 0);
    \coordinate (nx3) at (-3.8, -0.75);
    \coordinate (ny1) at (3.8, 0.75);
    \coordinate (ny2) at (4, 0);
    \coordinate (ny3) at (3.8, -0.75);
    \node[ballnode] (Nx1) at (nx1) {};
    \node[ballnode] (Nx2) at (nx2) {};
    \node[ballnode] (Nx3) at (nx3) {};
    \node[ballnode] (Ny1) at (ny1) {};
    \node[ballnode] (Ny2) at (ny2) {};
    \node[ballnode] (Ny3) at (ny3) {};
    \node[missingnode] (newVstar) at (vstar_new) {};

    \node[vertex] (X) at (x) {$x$};
    \node[pathnode] (Z) at (z) {$z_x$};
    \node[pathnode] (W) at (w) {$z_y$};
    \node[vertex] (Y) at (y) {$y$};

    \draw[treeedge] (X) -- (Z);
    \draw[treeedge] (W) -- (Y);

    \node[labelnode, yshift=5mm] at ($(X)!0.5!(W)$) {};

    \node[above, yshift=5mm] at ($(X)!0.5!(Y)$) {};


    \draw[treeedge] (Z) -- (W) {};

    \draw[treeedge] (X) -- (Nx1);
    \draw[treeedge] (X) -- (Nx3);
    \draw[treeedge] (Nx2) -- (Nx3);
    \draw[treeedge] (Y) -- (Ny1);
    \draw[treeedge] (Y) -- (Ny2);
    \draw[treeedge] (Y) -- (Ny3);
    
    \node[align=center, font=\small, text width=5cm] at (0, -1.5) {
        \textbf{D}
    };

\end{tikzpicture}
}
\caption{The stages of the construction presented in Lemma~\ref{lem:bounded-span}. \textbf{A} depicts the balls $B(x,r),B(y,r)$, along with the shortest path between $x$ and $y$. \textbf{B} depicts the graph $G'$ in which $d(x,v^\star)=d(y,v^\star)=\frac{1}{2}d(x,y)$. \textbf{C} depicts the tree $T^\star\subseteq B(v^\star,(1+\eps)\left(\frac{1}{2}d(x,y)+r\right)$. \textbf{D} depicts the final tree $T$.}
\label{fig:bounded-span}
\end{figure}
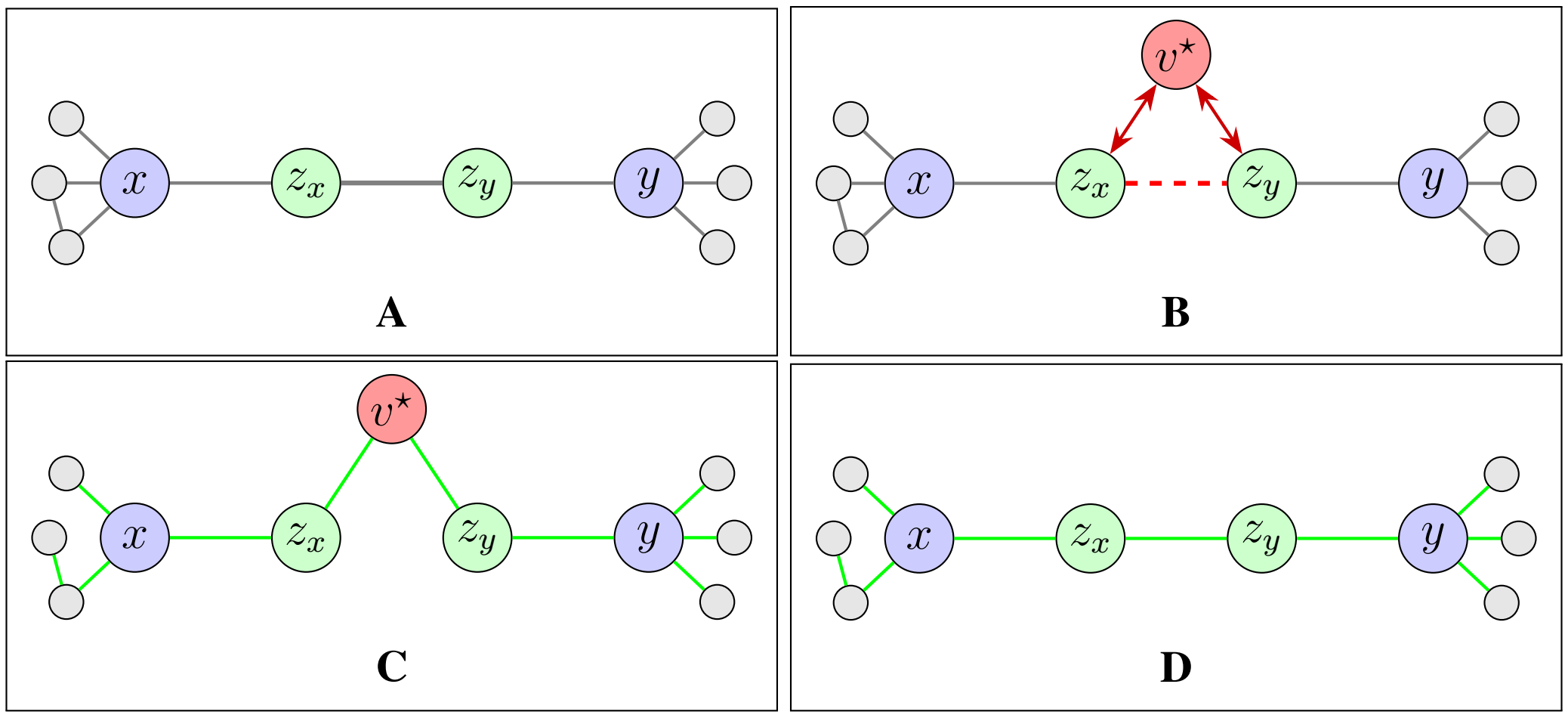

We consider two different cases.
In the first case there is a vertex $v^\star \in G$ such that $d(x,v^\star) = d(y,v^\star) = \frac{1}{2}d(x,y)$, and we apply Theorem~\ref{thm:slt} to $G$ with root $v^\star$ to obtain a tree $T^\star$.
We then choose $T \subseteq T^\star$ to be the subtree of $T^\star$ containing all the vertices at distance at most $(1+\eps)\left(\frac{1}{2}d(x,y)+r\right)$ from $v^\star$.
The span property holds by Theorem~\ref{thm:slt} and by the triangle inequality.
The diameter property holds by the construction.
The weight property hold by Theorem~\ref{thm:slt} since $T \subseteq T^\star$.

If there is no such vertex, we construct a new graph $G'=(V',E')$ as follows:
let $x,\dots,z_x,z_y\dots,y$ be a shortest path between $x$ and $y$, such that $d(x,z_x) < \frac{1}{2}d(x,y) < d(x,z_y)$.
In this case, $v^\star$ will be a new vertex and $V' = V\cup\set{v^\star},E'=(E\setminus\{(z_x,z_y)\})\cup\set{(z_x,v^\star),(z_y,v^\star)}$, where $w(z_x,v^\star) = \frac{1}{2}d(x,y) - d(x,z_x)$ and $w(z_y,v^\star) = d(z_x,z_y) - d(z_x,v^\star)$.
This is the augmented graph presented in Figure~\ref{fig:bounded-span}B.

First, we claim that $w(MST(G')) \leq \frac{3}{2}w(MST(G))$.
If $(z_x,z_y) \in MST(G)$, then $T = (MST(G)\setminus\{(z_x,z_y)\})\cup\set{(z_x,v^\star),(z_y,v^\star)}$ is a spanning tree of $G'$ with weight $w(MST(G))$.
If $(z_x,z_y) \notin MST(G)$, then $T = MST(G) \cup \set{(z_y,v^\star)}$ is a spanning tree of $G'$.
W.l.o.g assume that $d(z_y,v^\star) \leq d(z_x,v^\star)$.
Let $P$ be the path form $z_x$ to $z_y$ in $MST(G)$.
$w(MST(G)) \geq w(P)$ since $P \subseteq MST(G)$.
Also, by the triangle inequality, $w(P) \geq d(x,y)$.
By the assumption on $d(z_y,v^\star)$, $d(z_y,v^\star) \leq \frac{1}{2}d(x,y) \leq \frac{1}{2}w(P) \leq \frac{1}{2}w(MST(G))$, hence $w(T) \leq \frac{3}{2}w(MST(G))$.

We now apply Theorem~\ref{thm:slt} to $G'$ with $v^\star$ as a root, and obtain a tree $\bar{T}^\star$.
We set $T^\star$ to be the union of all the paths in $\bar{T}^\star$ starting at $v^\star$ with length $\leq (1+\eps)\left(\frac{1}{2}d(x,y)+r\right)$ (see Figure~\ref{fig:bounded-span}C).
If $(z_x,v^\star),(z_y,v^\star) \in T^\star$, we set $T=(T^\star\setminus\set{(z_x,v^\star),(z_y,v^\star)})\cup\set{(z_x,z_y)}$ (this case is illustrated in  Figure~\ref{fig:bounded-span}D).
Otherwise, w.l.o.g $(z_x,v^\star) \in T^\star$, and we set $T =T^\star\setminus\set{(z_x,v^\star)}$.
In both cases $T$ is a spanning tree of $B(x,r)\cup B(y,r)$ with at most the same weight as $T^\star$.
The span and diameter properties hold as before, and the weight property holds by Theorem~\ref{thm:slt} and since we have shown that $w(MST(G')) \leq \frac{3}{2}w(MST(G))$.

\end{proof}

\begin{proofof}{Theorem \ref{thm:subtree-cover}}
Denote $\eps_1 = \frac{\eps}{8}$ and $\eps_2 = \frac{\eps}{4}$.
We begin by constructing an $\eps_1\diam(G)$ net of $G$, denoted $N$.
For any two vertices $x, y \in N$, $\mathcal{T}$ contains the tree obtained by applying Lemma~\ref{lem:bounded-span} with $r = \eps_1$ and with $\eps = \eps_2$.
The diameter of each tree is $\leq (1+\eps_2)(1+2\eps_1)\diam(G) = (1+\eps_2)^2\diam(G)$.
For any $\eps \in (0,1)$, $\left(1+\frac{\eps}{4}\right)^2 \leq (1+\eps)$, hence the diameter of each tree is as required.
The weight of each tree $O\left(\frac{1}{\eps}\right)w(MST(G)$, and by the doubling dimension property $|N| = \left(\frac{1}{\eps}\right)^{O(d)}$.
This yields the bound on the total weight.
In order to complete the proof, we note that for any two vertices $x,y \in G$, there are matching net points $x',y' \in N$ such that $d(x,x'),d(y,y') \leq \eps_1$, hence there is a tree which contains both $x$ and $y$.
\end{proofof}

\section{Bounding the optimal cost of MAL in unweighted cycles}\label{sec:mal-cycle}
Let $C_n$ be the $n$-vertex cycle, and let $\Delta$ be its diameter (which is equal to its radius).
In \cite{KMMS24}, it was shown that $MAL(C_n,\Delta)$ admits an optimal solution of weight $\Theta(n^2)$.
The results of \cite{CDO25} include an algorithm for $MAL(G,\age)$ for cases in which $\age \geq 2R(G)$.
By applying this algorithm to $C_n$ we obtain a connected labeling with age $2\Delta$ and with weight which is up to an additive constant from the optimal solution, using $\Theta(n)$ labels.
In this section we complete the characterization of the optimal cost of an aged labeling of $C_n$.
As a byproduct we provide a constant factor approximation for $MAL(C_n,\age)$ with $\age \in [\age + 1,2\Delta - 1]$ and prove Theorem~\ref{thm:mal-cycle}.
The upper bound can be obtained by using the notion of bounded subtree covers:

\begin{lemma}
Let $C_n$ be the unweighted graph with $n$ vertices, and denote $\Delta=\diam(C_n)$.
For every $\age \in [\Delta + 1, 2\Delta]$, there is an $\age$-bounded subtree cover of $C_n$ of size $\lceil\frac{n}{\age - \Delta}\rceil$ with weight $\age \cdot \lceil\frac{n}{\age - \Delta}\rceil$.
\end{lemma}
\begin{proof}
Denote by $v_0,...,v_{n-1}$ the vertices of $C_n$, and for every $i \in \mathbb{Z}$ let $v_i$ be the same vertex as $v_{i \% (n-1)}$, where $\%$ is the module operation.
For every $i \in [\lceil\frac{n}{\age - \Delta}\rceil]$, we consider the vertex $v^{(i)} = v_{i\cdot(\age-\Delta)}$ and the path $P_i$ of length $\age$ going clockwise from $v^{(i)}$.
We set $\mathcal{T} = \{P_i|i\in[\lceil\frac{n}{\age - \Delta}\rceil]\}$.
All the elements of $\mathcal{T}$ are paths of length $\age$ which are in particular trees with diameter $\leq \age$.
Given $u,v \in C_n$, assume w.l.o.g. that the shortest path from $u$ to $v$ is going clockwise.
By the construction, there is an $i \in [\lceil\frac{n}{\age - \Delta}\rceil]$ such that the shortest path from $v^{(i)}$ to $v$ is going clockwise, and $d(v,v^{(i)}) \leq \age - \Delta$.
As a result, since $d(u,v) \leq \Delta$, the clockwise path from $v^{(i)}$ at length $\age$ goes through both $u$ and $v$, so $u,v \in P_i$, and $\mathcal{T}$ is indeed an $\age$-bounded subtree cover.
The weight of $\mathcal{T}$ is $\age \cdot \lceil\frac{n}{\age - \Delta}\rceil$ since it is composed of $\lceil\frac{n}{\age - \Delta}\rceil$ paths of length $\age$.
$w(MST(C_n)) = n - 1$, implying the required bound on the lightness.
\end{proof}

By Corollary~\ref{cor:tree-cover}:
\begin{corollary}\label{cor:cycle-upper-bound}
Let $C_n$ be the unweighted graph with $n$ vertices, and denote $\Delta=\diam(C_n)$.
For every $\age \in [\Delta + 1, 2\Delta]$, we can construct in polynomial time a labeling $\lambda$ such that $(C_n,\lambda)$ is temporally connected, $L_\lambda \leq \age$, and $|\lambda| \leq \age \cdot \lceil\frac{n}{\age - \Delta}\rceil$.
\end{corollary}

We continue with the lower bound:
\begin{lemma}\label{lem:cycle-lower-bound}
Let $(C_n, \lambda)$ be a temporally connected cycle with $n$ vertices.
For every $\age > \frac{n}{2}$, if $L_\lambda \leq \age$, then $|\lambda| \geq n\cdot\lfloor\frac{\age}{2\age - n}\rfloor$
\end{lemma}
\begin{proof}
Let $\age > \frac{n}{2}$ be a parameter such that $L_\lambda \leq \age$.
Let $e = (u,v)$ be an edge in $C_n$, and let $t_1\leq t_2 \in [\age]$ be two labels such that $\lambda(e) \cap [t_1, t_2] \neq \emptyset$.
Let $u',v'$ be the vertices such that $d(u',u) = t_1 - 1$, $d(v, v') = n - (\age + t_1 + 1)$, and such that the shortest paths matching these distances don't go through $e$.
$d(u',v') = n - \age - 1$, and the shortest path from $u'$ to $v'$ goes through $e$.
The temporal path from $u'$ to $v'$ in $\lambda$ must also go through $e$, since the other path between $u'$ and $v'$ is of length $\age + 1 > L_\lambda$.
This temporal path can't get from $u'$ to $u$ before $d(u,u') = t_1 - 1$, and since $\lambda(e) \cap [t, t+ s] = \emptyset$ it can't get to $v$ before $t_2 + 1$.
Since $d(v,v') = n - (\age + t_1 + 1)$, it can't get to $v'$ before $t_2 + 1 + n - (\age + t_1 + 1) = (n - \age) + (t_2 - t_1)$.
If $t_2 - t_1 \geq 2\age - n + 1$, the term above is $\geq \age + 1 > L_\lambda$, contradicting the definition of $L_\lambda$, hence $t_2 - t_1 \leq 2\age - n$.
As a result, by considering disjoint consecutive subsequences of $[\age]$ of size $2\age - n$ and noting that at least one label from each of these subsequences is in $\lambda(e)$, we obtian that $|\lambda(e)| \geq \lfloor\frac{\age}{2\age - n}\rfloor$.
Since this holds for every edge, we obtain that in total $|\lambda| \geq n\cdot\lfloor\frac{\age}{2\age - n}\rfloor$, as required.
\end{proof}

Notice that the bound in Lemma~\ref{cor:cycle-upper-bound} is equal to $O(\frac{n\age}{\age - \Delta})$, and that since $n \geq 2\Delta$ the bound from Lemma~\ref{lem:cycle-lower-bound} is $n\cdot\lfloor\frac{\age}{2\age - n}\rfloor \leq n\cdot\lfloor\frac{\age}{2(\age - \Delta)}\rfloor = \Omega(\frac{n\age}{\Delta-\age})$, implying Theorem~\ref{thm:mal-cycle}.

\section{Exact algorithms for WML}\label{sec:wml}
In \cite{KMMS24}, ML is solved via a reduction to the gossip problem \cite{B81}, but the algorithm isn't described explicitly.
Optimal solutions to ML are easy to construct, and are characterized in Lemma~\ref{lem:ml-opt} cited above.
The weighted problem is more involved.
Even in cycle graphs, there are two key differences in the problem's characterization:
\begin{itemize}
    \item In cycles with exactly $4$ vertices, utilizing the structure of the cycle is always beneficial in ML, but isn't necessarily beneficial in WML.
    \item In cycles with more than $4$ vertices, a subset of four edges with large weights might be utilized in order to reduce the cost for WML, while in ML this is never the case.
    Moreover, if one of these vertices is substantially heavier than the others, it might be beneficial to treat the cycle as we would treat the path graph obtained by removing this edge.
\end{itemize}

In Section~\ref{sec:wml-tree} we describe an optimal solution for WML in trees.
In Section~\ref{sec:wml-cycle} we describe an optimal solution for WML in cycle graphs, utilizing the algorithm for trees.
We conclude with an algorithm for WML in cactus graphs in Section~\ref{sec:wml-cactus}, in which we show how cactus graphs can be decomposed into components which are either trees or cycles, use a respective algorithm for each component, and combine the results into an optimal solution for the full cactus graph.

We make use of the following observation:

\begin{observation}\label{obs:utilization}
Denote by $G'$ the underlying graph of $G$ without its weights, and by $\lambda'$ a labeling identical to $\lambda$ on $G'$. If $(G,\lambda)$ is temporally connected, so is $(G',\lambda')$, and $|\lambda'| = |\lambda|_U$.
\end{observation}

We also use the notion of contraction:

\begin{definition}[Contraction]
Consider a graph $G=(V,E)$ and an edge $\bar{e} \in E$ with endpoints $u,v$.
The \myemph{contraction} of $G$ by $\bar{e}$ denoted $\contr{G}{\bar{e}}=(\contr{V}{\bar{e}},\contr{E}{\bar{e}})$ is defined as follows:
\begin{itemize}
    \item $\contr{V}{\bar{e}} = (V \setminus \{u,v\})\cup \{v^\star\}$, where $v^\star$ is a new vertex.
    \item $\contr{E}{\bar{e}}$ contains all the edges which were not incident on either $u$ or $v$, along with an edge $(z,v^\star)$ for any $z$ such that $(z,u)\in E$ or $(z,v) \in E$.
    The weight of $(z,v^\star)$ is set to be the same as the weight of the edge between $z$ and $u$ or $v$.
    If there are two such edges, we say that the new edge has a double origin, and the weight is chosen to be the minimum among the weights of these edges.
\end{itemize}

If $(G,\lambda)$ is a temporal graph we denote the new labeling function by $\contr{\lambda}{\bar{e}}$.
For any edge $e \in \contr{E}{\bar{e}}$, if $e \in E$ we set $\contr{\lambda}{\bar{e}}(e)=\lambda(e)$, if $e$ has a single origin $e' \in E$ we set $\contr{\lambda}{\bar{e}}(e)=\lambda(e')$, and if $e$ has a double origin from edges $e_1,e_2$, $\contr{\lambda}{\bar{e}}(e) = \lambda(e_1)\cup\lambda(e_2)$.

Given a subset $E' \subseteq E$, contraction of a structure $\square$ by $E'$ denoted $\contr{\square}{E'}$, is obtained by contracting all the edges of $E'$ one at a time.
Note that the order of the contractions doesn't change the resulting structure.
\end{definition}

\begin{observation}\label{obs:contraction}
If $(G,\lambda)$ is temporally connected, so is its contraction by an edge $\bar{e}$.
Moreover, $|\lambda|_U - |\lambda(\bar{e})| \geq |\contr{\lambda}{\bar{e}}|_U$ and $|\lambda| - |\lambda(\bar{e})|w(\bar{e}) \geq |\contr{\lambda}{\bar{e}}|$.
\end{observation}

Note that the observation above relies on the fact that the labels and weights are all from $\mathbb{N}$.
The following lemma, formulating and generalizing an algorithm from \cite{KMMS24,CDO25,CSS24}, serves as a building block in our algorithms:
\begin{lemma}\label{lem:rooted-tree}
Given a tree $T = (V,E)$, a root vertex $v_r \in V$ and a time parameter $t \geq \ecc(v_r)$, we can construct in polynomial time a labeling $\lambda$ of $T$ such that:
\begin{itemize}
    \item For any vertex $v \in V$, there is a temporal path $(e_1,t_1),...,(e_m,t_m)$ from $v$ to $v_r$ such that $t_m \leq \ecc(v_r)$.
    \item For any vertex $v \in V$, there is a temporal path $(e_1,t_1),...,(e_m,t_m)$ from $v_r$ to $v$ such that $t_1 - w(e_1) \geq t$.
    \item $|\lambda| = 2w(T)$.
    \item $|\lambda|_U = 2|V|-2$.
\end{itemize}
\end{lemma}
\begin{proof}
The construction is as follows: we initialize a set $A_1=\{v_r\}$ and an empty labeling function $\lambda_1$.
As long as $A_i \neq V$, we pick the vertex $v_i \in V \setminus A_i$ maximizing $d(v_i,A_i)$.
Let $e_1,...,e_m$ be the path connecting $v_i$ to $A_i$. 
We create $\lambda_{i+1}$ by adding paths to $\lambda$: $e_1,...,e_m$ at time $0$, and $e_m,...,e_1$ at time $t$.
We then set $A_{i+1}=A_i\cup\bigcup_{j=1}^me_j$.
The proof for the properties of the final labeling follows the same lines as the proof of Theorem~\ref{thm:tree-alg} given in Section~\ref{sec:tree}.
\end{proof}

Note that the first two requirements of the lemma imply that $(G,\lambda)$ is temporally connected.
\subsection{Trees}\label{sec:wml-tree}
Let $T$ be a weighted tree with $n$ vertices, and let $e^\star$ be an edge with maximal weight in $T$.
\begin{lemma}\label{lem:wml-tree-alg}
There is a polynomial time algorithm which given a tree $T$ produces a labeling $\lambda$ such that $(T,\lambda)$ is temporally connected and $|\lambda|=2w(T)-w(e^\star)$.
\end{lemma}
\begin{proof}
Denote $e^\star=(u^\star,v^\star)$, and let $T_{u^\star},T_{v^\star}$ be the two trees obtained by removing $e$ from $T$ such that $u^\star \in T_{u^\star}$ and $v^\star \in T_{v^\star}$.
We apply Lemma~\ref{lem:rooted-tree} to both $T_{u^\star}$ and $T_{v^\star}$, with respective roots $u^\star$ and $v^\star$, and with $t = \max\{\ecc(T_{u^\star},u^\star),\ecc(T_{v^\star},v^\star)\} + w(e^\star)$, to obtain two labeling $\lambda_{u^\star},\lambda_{v^\star}$.
For any $e \neq e^\star$, we set $\lambda(e) = \begin{cases}\lambda_{u^\star}(e), e\in T_{u^\star}\\ \lambda_{v^\star}(e), e\in T_{v^\star}\end{cases}$, and $\lambda(e^\star) =  \{t\}$.

$(T,\lambda)$ is temporally connected: consider two vertices $u,v \in V$.
If $(u,v) \in T_{u^\star}$ or $(u,v) \in T_{v^\star}$, they are temporally connected by Lemma~\ref{lem:rooted-tree}.
Otherwise, assume w.l.o.g. that $u \in T_{u^\star}$ and $v \in T_{v^\star}$.
There is a temporal path $(e_1^u,t_1^u),...,(e_{m_u}^u,t_{m_1}^u)$ from $u$ to $u^\star$ with $t_{m_1}^u \leq \ecc(T_u,u^\star) \leq t - w(e^\star) $, and a temporal path $(e_1^v,t_1^v),...,(e_{m_v}^u,t_{m_v}^v)$ from $v^\star$ to $v$ with $t_1^v \geq t$, hence we may concatenate them with the edge $(e^\star, t)$ to obtain a connected path.
By Lemma~\ref{lem:rooted-tree} and by the construction of $\lambda$, $|\lambda| = 2w(T) - w(e^\star)$, and the run time of the construction is polynomial.
\end{proof}

In order to show that this algorithm is indeed optimal, we introduce the following notion:
\begin{definition}[Label separator]
An edge $e \in E$ is a \myemph{label separator} of a labeling $\lambda$ if:
\begin{itemize}
    \item $|\lambda(e)| = 1$.
    \item $(V,E(\lambda)\setminus\{e\})$ is not a connected graph.
\end{itemize}
\end{definition}

Our initial observation is that even in general temporal graphs, there is \emph{at most} one label separator:

\begin{lemma}\label{lem:label-sep}
Let $(G,\lambda)$ be a temporally connected graph, then $\lambda$ has at most one label separator.
\end{lemma}
\begin{proof}
Assume by contradiction that $\lambda$ has two label separators, $e_1,e_2$, with endpoints $(a_1,b_1)$ and $(a_2,b_2)$ and respective labels $t_1,t_2$.
The graph $(V,E(\lambda)\setminus\{e_1,e_2\})$ has three connected components, and we may assume w.l.o.g that one of them contains $b_1$ and $a_2$, one of them contains $a_1$, and one of them contains $b_2$.
Temporal paths between $a_1$ and $b_2$ must traverse both $e_1$ and $e_2$.
As a result, the temporal path from $a_1$ to $b_2$ must begin with label $t_1$ and end with label $t_2$ implying $t_1 < t_2$.
On the other hand, the temporal path from $b_2$ to $a_1$ must begin with label $t_2$ and end with label $t_1$, implying $t_2 < t_1$, and we obtained a contradiction.
\end{proof}

Since all the edges in a tree must be utilized for the graph to be temporally connected, and since at most one of these edges can be utilized only once, we obtain the following corollary, proving the optimality of our algorithm:
\begin{corollary}\label{cor:tree}
Let $(T,\lambda)$ be a temporally connected tree and let $e^\star$ be an edge in $T$ with maximal weight, then $|\lambda| \geq 2w(T)-w(e^\star)$.
\end{corollary}




\subsection{Cycle graphs}\label{sec:wml-cycle}
Let $C$ be an $n$ vertex weighted cycle graph $v_1-...-v_n-v_1$, with edges denoted $e_1,...,e_n$.
We assume w.l.o.g. that $e_n=(v_1,v_n)$ is the edge with the maximal weight in the graph.
We denote by $L_C$ the path graph obtained by removing $e_n$ from $C$.
Let $E_{\max}\subseteq C$ be the set containing the $4$ heaviest edges in $C$, i.e. $|E_{\max}| = 4$ and for every $e \in E_{\max}$ and $e' \in E\setminus E_{\max}$, $w(e) \geq w(e')$.
Denote $E_{\min}=E\setminus E_{\max}$.

\begin{lemma}\label{lem:cycle-alg}
If $n \geq 4$, there is a polynomial time algorithm which given a weighted cycle graph $C$ produces a labeling $\lambda$ such that $(C,\lambda)$ is temporally connected and $|\lambda|=w(E_{\max})+3w(E_{\min})$.
\end{lemma}
\begin{proof}
Denote $E_{\max}=\{e_1,e_2,e_3,e_4\}$, and assume w.l.o.g. that there are line segments $L_1,...,L_4$ such that $L_1$ connects the right endpoint of $e_1$ to the to the left endpoint of $e_2$, $L_2$ connects the right endpoint of $e_2$ to the left endpoint of $e_3$ and so on.
We denote $t_1 = \max_{i\in [4]}w(e_i)$ and $t_2=\max_{i \in [4]}w(L_i)$.
We also denote for each $i \in [4]$, $L_i = e_i^{(1)},...,e_i^{(|L_i|)}$, where $e_i^{(1)}$ is the edge sharing an end point with $e_i$.
We construct $\lambda$ as follows: we begin by setting $\lambda(e_1)=\lambda(e_3) = \{t_1+t_2\}$ and $\lambda(e_2)=\lambda(e_2) = \{2t_1+2t_2\}$.
Then, for $i \in [4]$ and $j \in [|L_i|]$, we denote $w_i^{(j)} = \sum_{\ell = 1}^{j-1}w(e_i^{(\ell)})$.
If $i \in \{1,3\}$ then
\begin{center}
 $\lambda(e_i^{(j)}) = \left\{\begin{array}{cc}
 t_2 - w_i^{(j)} + w(e_i^{(j)})&  \\
 t_1 + 2t_2 - (w(L_i)-w_i^{(j)}) \\
 2t_1+3t_2 - w_i^{(j)} + w(e_i^{(j)})& 
\end{array}\right\}$,
\end{center}
\begin{center}$\lambda(e_i^{(j)}) = \left\{\begin{array}{cc}
     t_2 - (w(L_i)-w_i^{(j)}))&  \\
     t_1 + 2t_2 - w_i^{(j)} + w(e_i^{(j)}) \\
     2t_1+3t_2 - (w(L_i)-w_i^{(j)})& 
\end{array}\right\}$.
\end{center}

A drawing illustrating this proposed labeling is presented in Figure~\ref{fig:cycle}.
For every vertex in $L_1$, by the definitions of $t_1$ and $t_2$ there is a temporal path going clockwise until it arrives to the vertex at the intersection of $L_1$ and $e_3$, and a temporal path going counter-clockwise until it arrives to the vertex at the intersection of $L_3$ and $e_3$.
These two paths connect the vertex to every other vertex in the cycle.
Similar arguments can be made for the other line segments as well.
The weight requirement holds by definition.

\end{proof}
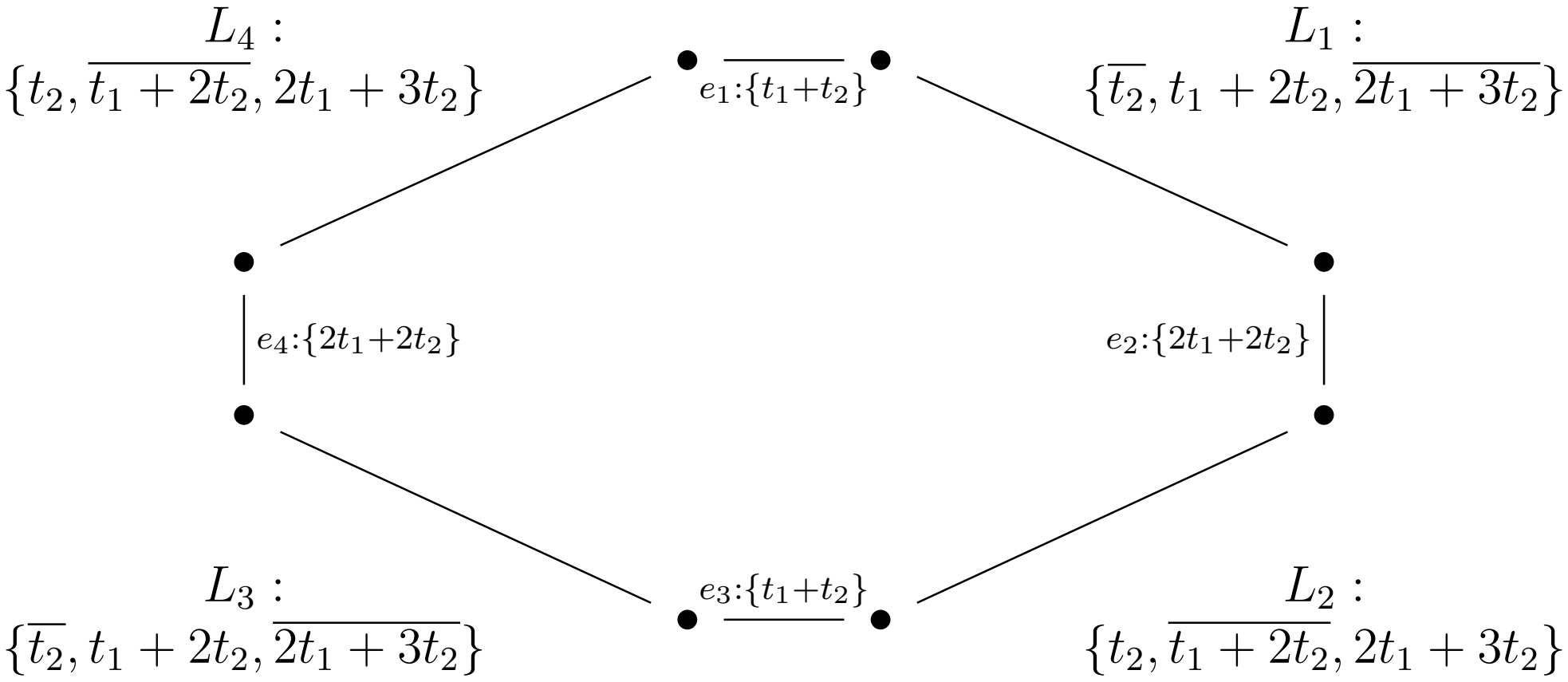
\begin{figure}[htp]
    \centering
\begin{tikzcd}
	\begin{array}{c} L_4:\\\{t_2,\overline{t_1+2t_2},2t_1+3t_2\} \end{array} & \bullet & \bullet & \begin{array}{c} L_1:\\\{\overline{t_2},t_1+2t_2,\overline{2t_1+3t_2}\} \end{array} \\
	\bullet &&& \bullet \\
	\bullet &&& \bullet \\
	\begin{array}{c} L_3:\\\{\overline{t_2},t_1+2t_2,\overline{2t_1+3t_2}\} \end{array} & \bullet & \bullet & \begin{array}{c} L_2:\\\{t_2,\overline{t_1+2t_2},2t_1+3t_2\} \end{array}
	\arrow["{e_1:\{t_1+t_2\}}"', no head, from=1-2, to=1-3]
	\arrow[""{name=0, anchor=center, inner sep=0}, no head, from=1-3, to=2-4]
	\arrow[""{name=1, anchor=center, inner sep=0}, no head, from=2-1, to=1-2]
	\arrow["{e_4:\{2t_1+2t_2\}}", no head, from=2-1, to=3-1]
	\arrow["{e_2:\{2t_1+2t_2\}}"', no head, from=2-4, to=3-4]
	\arrow[""{name=2, anchor=center, inner sep=0}, no head, from=3-4, to=4-3]
	\arrow[""{name=3, anchor=center, inner sep=0}, no head, from=4-2, to=3-1]
	\arrow["{e_3:\{t_1+t_2\}}"', no head, from=4-3, to=4-2]
\end{tikzcd}
\caption{Our proposed labeling for a cycle graph. For the edges $e_1,...,e_4$, a single label is added in the time given above. If a line $L_i$, is marked with a time label $t$ in the diagram, we add $L$ to $\lambda$ at time $t-t_2$.
If a line $L_i$, is marked with a time label $\overline{t}$ in the diagram, we add the reversed version of $L$ to $\lambda$ at time $t-t_2$.}
\label{fig:cycle}
\end{figure}

Our final algorithm will run the tree algorithm from Lemma~\ref{lem:wml-tree-alg} on $L_C$ and the cycle algorithm from Lemma~\ref{lem:cycle-alg} on $C$, and will return the labeling with the minimal cost.
The following lemma gives a lower bound on the cost of the optimal solution:

\begin{lemma}
Let $(C,\lambda)$ be a temporally connected cycle graph, let $\lambda_1$ be an optimal solution for WML on $L_C$, and let $\lambda_2$ be the solution obtained by applying Lemma~\ref{lem:cycle-alg} to $C$.
The following conditions hold:
\begin{itemize}
    \item If the edges of $E(\lambda)$ form a path graph, $|\lambda| \geq |\lambda_1|$.
    \item If $E(\lambda) = E$ and there are at most $3$ edges in $C$ with utilization $1$, $|\lambda| \geq |\lambda_1|$.
    \item If there are $4$ edges in $C$ with utilization $1$, $|\lambda| \geq |\lambda_2|$.
\end{itemize}
\end{lemma}
\begin{proof}

$ $

\begin{itemize}
    \item Let $L$ be the path graph spanned by $E(\lambda)$.
    If $L=L_C$, the claim holds trivially.
    Otherwise, let $e$ be the edge from $C$ which isn't in $L$, and let $e^\star$ be the heaviest edge in $L_C$.
    $e_n \in L$, hence by Corollary~\ref{cor:tree} and since $w(e_n),w(e^\star)\geq w(e)$: 
    \begin{align*}
        |\lambda| \geq 2w(L)-w(e_n) &= \\
        2w(C)-2w(e)-w(e_n) &= \\
        w(L_C) + w(C) - 2w(e) &\geq \\
        w(L_C)+w(C)-w(e_n)-w(e^\star)& = \\2w(L_C)-w(e^\star) &= |\lambda_1|.
    \end{align*}
    \item We prove the claim via induction over $n$.
    The base case is when $n = 3$.
    Each edge is utilized at least once, and by the maximality of $(v_1,v_n)$ we have that $|\lambda| \geq 2w(v_1,v_2)+w(v_2,v_3) \geq |\lambda_1|$.
    Now, assume that the claim is correct for $n - 1$, and that $n \geq 4$.
    There is an edge $e$ with utilization at least $2$.
    Consider the contraction $(\contr{C}{e},\contr{\lambda}{e})$.
    $\contr{\lambda}{e}$ utilizes all the edges in $\contr{C}{e}$ and has at most $3$ edges with utilization $1$.
    Denote by $\lambda'$ the optimal solution on the line $L_{\contr{C}{e}}$.
    By the induction's assumption, $|\lambda| = 2w(e)+|\contr{\lambda}{e}| \geq 2w(e)+|\lambda'|$.
    By Corollary~\ref{cor:tree} and by the same algebraic considerations from the previous item $2w(e)+|\lambda'| \leq |\lambda_1|$.
    \item If $n = 4$, the claim holds trivially.
    Otherwise, denote $E_1 = \{e\in C||\lambda(e)|=1\}$ and $E_2=C\setminus E_1$.
    For any $e \in E_2$, $\lambda(e) \geq 3$, or else by contracting $E_2\setminus\{e\}$ we obtain by Observation~\ref{obs:contraction}, a temporally connected cycle with $5$ edges which has $4$ edges with utilization $1$ and one edge with utilization $2$, for a total utilization of $6$.
    Due to Observation~\ref{obs:utilization}, this is a contradiction to Lemma~\ref{lem:ml-opt}.
    As a result, $|\lambda| \geq w(E_1)+3w(E_2)$, and by Lemma~\ref{lem:cycle-alg} this is at least $|\lambda_2|$.
\end{itemize}
\end{proof}

We note that by Lemma~\ref{lem:ml-opt} if $(C,\lambda$) is temporally connected  there are at most $4$ edges with utilization $1$, and the lemma above grants the optimality of our algorithm.

\subsection{Cactus graphs}\label{sec:wml-cactus}

\begin{definition}[Cactus graph]
A graph $G=(V,E)$ is a \myemph{cactus graph} if any edge $e \in E$ is a part of at most one simple cycle in $G$.
\end{definition}

The family of cactus graphs can also be characterized as the family of $K_4'$-minor free graphs, where $K_4'$ is the full graph on $4$ vertices with a single arbitrary edge removed.
As a result, it is evident that the family of cactus graphs is closed under contraction.
We characterize subgraphs of a cactus graph in the following manner:

\begin{definition}[Cactus component]
A subgraph $C \subseteq G$ of a cactus graph is a \myemph{cactus component} if it is either a cycle or a maximal connected component composed of edges which are not a part of any cycle (and hence a tree).
Denote by $E(C)$ the edges of $C$ and by $V(C)$ the vertices of $C$.
Given a temporally connected cactus graph $(G,\lambda)$, a cactus component $C\subseteq G$ is \myemph{reducing} if $\sum_{e\in E(C)}|\lambda(e)|<2(|V(C)|-1)$.
A cactus component is \myemph{reducible} if it is either reducing or if there is a subset of its edges such that contracting the component by these edges yields a reducing component.
Otherwise, it is \myemph{irreducible}.
\end{definition}

\begin{observation}
Let $G$ be a cactus graph, we can find in polynomial time a decomposition $\mathcal{P}$ of $G$ into cactus components such that each edge in $G$ appears in exactly one component from $\mathcal{P}$.
\end{observation}

We combine this decomposition with the following lemma:
\begin{lemma}\label{lem:cactus-alg}
Given a cactus component $C \subseteq G$, there is an algorithm which in polynomial time provides a labeling $\lambda$ such that $(G,\lambda)$ is temporally connected and $|\lambda| = 2w(\contr{G}{C})+|\lambda_C|$, where $\lambda_C$ is the optimal solution to WML on $C$.
\end{lemma}
\begin{proof}
We begin by calculating an optimal solution to WML on $C$, $\lambda_C$, using either our tree algorithm if $C$ is a tree or our cycle algorithm if $C$ is a cycle.
Then, we run the rooted tree algorithm of Lemma~\ref{lem:rooted-tree} on $\contr{G}{C}$ with the vertex to which $C$ was contracted as a root and with time parameter $L_{\lambda_C}+2\diam(\contr{G}{C}))$ to obtain a labeling $\lambda$.
Afterwards, for each edge $e \in C$, and for each $t \in \lambda_C(t)$, we add to the final labeling $\lambda(e)$ the label $t + \diam(\contr{G}{C})$.
The cost requirement holds due the properties of Lemma~\ref{lem:rooted-tree} and by the optimality of $\lambda_C$.
This labeling connects $G$: for any two points $v_1,v_2 \in G$, the path from $v_1$ to $v_2$ can be split to $3$ components: a path from $v_1$ to a vertex $v_1' \in C$ in $\contr{G}{C}$, a path within $C$ from $v_1'$ to a vertex $v_2' \in C$, and a path from $v_2'$ to $v_2$ in $\contr{G}{C}$.
By the construction of Lemma~\ref{lem:rooted-tree}, there is a temporal path from from $v_1$ to $v_1'$ which arrives at time $\diam(\contr{G}{C})$.
By the construction of $\lambda_C$, there is a path from $v_1'$ to $v_2'$ which starts after $\diam(\contr{G}{C})$ and arrives before $L_{\lambda_C} + \diam(\contr{G}{C})$.
Again by Lemma~\ref{lem:rooted-tree} there is $v_2'$ to $v_2$ which starts after $\diam(C)+\diam(\contr{G}{C})$.
By concatenating all these paths we obtain a temporal path from $v_1$ to $v_2$.
\end{proof}

Our algorithm is as follows:
First, we calculate a cactus decomposition of $G$, $\mathcal{P}$.
Then, we iterate over these components, apply Lemma~\ref{lem:cactus-alg} for each of them, and return the solution with the minimal cost.
We are now ready to show the algorithm's optimality.
Cactus graphs have the following property with respect to time labelings, which simplifies the algorithm's analysis:
\begin{observation}\label{obs:cactus}
Let $C\subseteq G$ be a cactus component, then any simple path between two vertices in $C$ is fully contained in $C$.
As a result, if $(G,\lambda)$ is a temporally connected cactus graph and $C \subseteq G$ is a cactus component, $(C,\lambda^C)$ is temporally connected, where $\lambda^C$ is the restriction of $\lambda$ to the edges of $C$.
\end{observation}

\begin{lemma}
Let $(G,\lambda)$ be a temporally connected cactus graph. $G$ has at most one unique reducing cactus component.
\end{lemma}
\begin{proof}
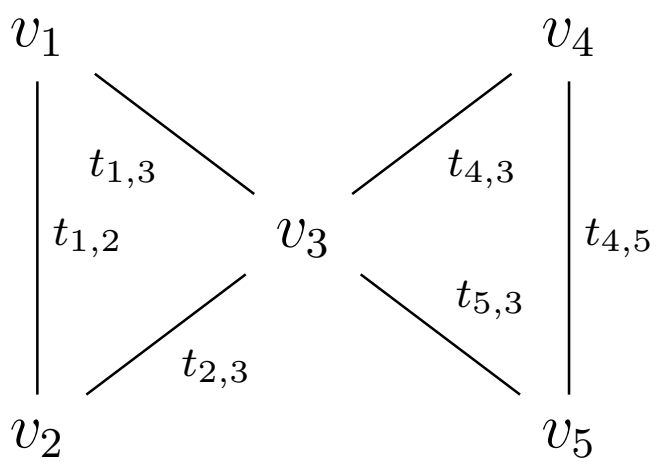
\begin{figure}[htp]
    \centering
\begin{tikzcd}
	{v_1} && {v_4}\\
	& {v_3} &\\
	{v_2} && {v_5}
        \arrow["{t_{1,2}}", color={rgb,255:red,0;green,0;blue,0}, no head, from=1-1, to=3-1]
	\arrow["{t_{4,5}}", color={rgb,255:red,0;green,0;blue,0}, no head, from=1-3, to=3-3]
	\arrow["{t_{1,3}}", no head, from=2-2, to=1-1]
	\arrow["{t_{4,3}}"', no head, from=2-2, to=1-3]
	\arrow["{t_{5,3}}", color={rgb,255:red,0;green,0;blue,0}, no head, from=2-2, to=3-3]
	\arrow["{t_{2,3}}"', color={rgb,255:red,0;green,0;blue,0}, no head, from=3-1, to=2-2]
\end{tikzcd}
    \caption{The graph for \textbf{Case C}, and its matching labels. In order to obtain a contradiction to the graph's connectivity, we assume w.l.o.g. that $t_{1,3} \leq t_{2,3},t_{4,3},t_{5,3}$, and that the path from $v_4$ to $v_1$ goes through the edge $(v_3,v_4)$.}
    \label{fig:bad-one-cycles}
\end{figure}
We show the claim via induction over $n$.
When $n = 2$, the claim holds trivially since there can only be one cactus component.
Assume that the claim holds for any $n' < n$, and assume by contradiction that there are two different reducing cactus components, $C_1,C_2$.
\begin{itemize}
    \item \textbf{Case A:} \emph{There is an edge $e \in E \setminus (C_1\cup C_2)$}. We may contract $e$ without changing $C_1$ and $C_2$ so they are still reducing components in the new graph, but the new graph has $n - 1$ vertices and this is a contradiction to the induction's assumption.
    \item \textbf{Case B:} \emph{There is an edge in $C_1$ with utilization at least $2$}.
    We first note that it can't be the only edge in $C_1$, or else $C_1$ isn't reducing.
    By definition, contracting $C_1$ by this edge yields a reducing component, and doesn't change $C_2$.
    Again, we obtain a cactus graph with $n - 1$ vertices and two reducing components, contradicting the induction's assumption. 
    \item \textbf{Case C:} \emph{Neither of the above}.
    $G$ is composed only by $C_1$ and $C_2$, and the utilization of all the edges in $G$ is $1$.
    Since the restriction of $\lambda$ to a component induces a temporally connected graph on the component, by Lemma~\ref{lem:ml-opt} both $C_1$ and $C_2$ can be only $4$-cycles or $3$-cycles.
    We may contract them to obtain a graph composed of two $3$-cycles which share a single vertex, as shown in Figure~\ref{fig:bad-one-cycles}.
    It is enough to show that such a graph can't be temporally connected, and in this case counting the number of labels and applying Lemma~\ref{lem:ml-opt} doesn't suffice.
    For every $i,j$ such that $(v_i,v_j)$ is an edge in the graph, denote by $t_{i,j}$ the label of the edge $(v_i,v_j)$.
    Assume w.l.o.g. that $t_{1,3}$ is the minimal label among the labels of edges connected to $v_3$.
    Since $t_{3,4},t_{3,5} \geq t_{1,3}$, a temporal path from either $v_4$ or $v_5$ to $v_1$ must go through the either of the edges $(v_4,v_3)$ or $(v_5,v_3)$, and then through the edges $(v_3,v_2)$ and $(v_2,v_1)$.
    Assume w.l.o.g. that the path goes through $(v_4,v_3)$.
    We obtain that $t_{1,2} > t_{2,3} > t_{4,3} \geq t_{1,3}$.
    The path from $v_2$ to $v_4$ can't go through $v_1$ since $t_{1,2} > t_{1,3}$, hence it goes through $(v_2,v_3)$.
    This path also can't go through $(v_3,v_4)$, since $t_{4,3} < t_{2,3}$, hence it goes through $(v_3,v_5)$ and $(v_5,v_4)$, implying $t_{4,5} > t_{5,3} > t_{2,3}$.
    By now we have fixed that: $t_{1,2} \leq t_{4,3} < t_{2,3} < t_{5,3} < t_{4,5}$.
    As a result, there can't be a path with increasing labels from $v_5$ to either $v_1$ or $v_2$, and we obtain a contradiction.
\end{itemize}
\end{proof}

Since a reducible cactus component can be made reducing by contractions which don't affect other cactus components, we obtain the following corollary:
\begin{corollary}\label{cor:irreducible}
Let $(G,\lambda)$ be a temporally connected cactus graph, then there is at most one reducible cactus component in $G$.
\end{corollary}

\begin{lemma}\label{lem:irreducible}
Let $(G,\lambda)$ be a temporally connected cactus graph, and let $C\subseteq G$ be an irreducible cactus component, then $|\lambda^C|\geq 2w(MST(C))$.
\end{lemma}
\begin{proof}
Denote $m = |V(C)|$.
If $m = 2$ the claim holds trivially.
If $m = 3$, $|\lambda^C|_U \geq 4$ and there are two edges in $e_1,e_2 \in C$ such that $|\lambda^C| \geq 2(w(e_1)+w(e_2)) \geq 2w(MST(C))$.
For $m \geq 4$, assume the claim holds for $m - 1$.
Note that $C$ has either $m$ or $m - 1$ edges, hence there is an edge $e \in C$ with $|\lambda(e)|\geq 2$.
Let $C' = \contr{C}{e}$.
Since $C$ is irreducible so is $C'$, and by the induction's assumption and by the fact that adding $e$ to the edges of $MST(C')$ in $C$ yields a spanning tree of $C$, we obtain
$|\lambda^C| \geq 2w(e)+2|\lambda^{C'}| \geq 2w(MST(C))$.
\end{proof}

\begin{lemma}
Our algorithm for cactus graphs provides an optimal solution.
\end{lemma}
\begin{proof}
Let $(G,\lambda)$ be a temporally connected cactus graph.
Consider the cactus decomposition of $G$, $\mathcal{P}$.
If there is no reducing component in $\lambda$, $|\lambda| \geq 2w(MST(G))$, and by applying the algorithm of Lemma~\ref{lem:cactus-alg} with respect to any cactus component we obtain a solution with cost strictly lower than this.
Otherwise, let $C$ be the reducible component in $\lambda$, and let $\lambda'$ be the result obtained by running the algorithm of Lemma~\ref{lem:cactus-alg} with respect to $C$.
The cost of $\lambda$ is the sum of its cost on the irreducible components and its cost in $C$.
By Lemma~\ref{lem:irreducible} and Corollary~\ref{cor:irreducible} the cost outside $C$ is at least $w(MST(\contr{G}{C}))$.
By Lemma~\ref{lem:cactus-alg} the sum of this cost and the cost of $\lambda$ on $P$ is at least $|\lambda'|$.
As a result, our algorithm is optimal.
\end{proof}

This concludes the proof of Theorem~\ref{thm:cactus}.

\section{Concluding remarks}
In this paper we expanded the research of minimum aged labeling into the regime of weighted graphs.
We presented a solution for WMAL on trees, and used it to obtain novel approximation algorithms for WMAL in more general graphs.
We introduced a specialized type of tree covers, and explained how to use it in order to construct algorithms for WMAL in graphs with bounded doubling dimension, and for MAL in cycle graphs.
We developed an exact algorithm for WML on cactus graphs, showing that the presence of weights introduces additional complexities in the characterization of the optimal solution even in cycle graphs.
Some questions still remain open, among them:
\begin{itemize}
    \item Are there other classes of graphs for which better results can be achieved?
    \item Is there a polynomial time algorithm for WML on general graphs? We are optimistic in this matter, and propose the following general direction: given a graph $G$, can we efficiently utilize shortest paths in $G$ in order to locate a cactus subgraph $G' \subseteq G$ such that the cost of connecting $G$ is at least the cost of connecting $G'$?
    If the answer is yes, our algorithm for cactus graphs can be used on $G'$ in order to obtain an optimal solution for $G$.
    \item How can the results improve when considering different cases of bicriteria approximations? e.g. when the maximal age is allowed to be $(1+\eps)\age$ or when only $\binom{n}{2}^{1-\eps}$ of the pairs in the graph are required to be temporally connected?
\end{itemize}

\bibliographystyle{alpha}
\bibliography{ref}

\begin{thebibliography}{KMMS24}

\bibitem[ABP90]{ABP90}
Baruch Awerbuch, Alan Baratz, and David Peleg.
\newblock Cost-sensitive analysis of communication protocols.
\newblock In {\em Proceedings of the ninth annual ACM symposium on Principles of distributed computing}, pages 177--187, 1990.

\bibitem[Bum81]{B81}
Richard~T Bumby.
\newblock A problem with telephones.
\newblock {\em SIAM Journal on Algebraic Discrete Methods}, 2(1):13--18, 1981.

\bibitem[CDO25]{CDO25}
Daniele Carnevale, Gianlorenzo D’Angelo, and Martin Olsen.
\newblock Approximating optimal labelings for temporal connectivity.
\newblock {\em Proceedings of the AAAI Conference on Artificial Intelligence}, 39(25):26490--26497, Apr. 2025.

\bibitem[CG06]{CG06}
Richard Cole and Lee-Ad Gottlieb.
\newblock Searching dynamic point sets in spaces with bounded doubling dimension.
\newblock In {\em Proc. of the 38th Ann. ACM Symp. on Theory of Computing (STOC 2006)}, pages 574--583, 2006.

\bibitem[CSS24]{CSS24}
Esteban Christiann, Eric Sanlaville, and Jason Schoeters.
\newblock {On Inefficiently Connecting Temporal Networks}.
\newblock In Arnaud Casteigts and Fabian Kuhn, editors, {\em 3rd Symposium on Algorithmic Foundations of Dynamic Networks (SAND 2024)}, volume 292 of {\em Leibniz International Proceedings in Informatics (LIPIcs)}, pages 8:1--8:19, Dagstuhl, Germany, 2024. Schloss Dagstuhl -- Leibniz-Zentrum f{\"u}r Informatik.

\bibitem[EP05]{EP01}
Michael Elkin and David Peleg.
\newblock Approximating k-spanner problems for k>2.
\newblock {\em Theoretical Computer Science}, 337(1):249--277, 2005.

\bibitem[HM06]{HM06}
S.~{Har-Peled} and M.~Mendel.
\newblock Fast construction of nets in low-dimensional metrics and their applications.
\newblock {\em SIAM Journal on Computing}, 35(5):1148--1184, 2006.

\bibitem[KKK02]{KeKlKu02}
David Kempe, Jon Kleinberg, and Amit Kumar.
\newblock Connectivity and inference problems for temporal networks.
\newblock {\em Journal of Computer and System Sciences}, 64(4):820--842, 2002.

\bibitem[KMMS24]{KMMS24}
Nina Klobas, George~B. Mertzios, Hendrik Molter, and Paul~G. Spirakis.
\newblock The complexity of computing optimum labelings for temporal connectivity.
\newblock {\em J. Comput. Syst. Sci.}, 146:103564, 2024.

\bibitem[KRY95]{KRY95}
S.~Khuller, B.~Raghavachari, and N.~Young.
\newblock Balancing minimum spanning trees and shortest-path trees.
\newblock {\em Algorithmica}, 14(4):305--321, Oct 1995.

\end{thebibliography}

\appendix
\newpage

\section{Improved results from \cite{CDO25}}\label{app:cdo-results}
\begin{table}[htp]
\centering
\begin{tabular}{|c|c|c|c|}
\hline
\multicolumn{1}{|c|}{$\age$}   & \multicolumn{1}{c|}{$\diam(G)$} & \multicolumn{1}{c|}{Approximation factor} & \multicolumn{1}{c|}{\textbf{Our Results}}  \\ \hline
$\age \geq \lceil 3/2\diam(G)\rceil$ and & $\Omega(\sqrt{n^{1/3}\cdot \log n})$  & $O(\sqrt{n \cdot \log n})$ & Approximation\\ \cline{2-3} 
$\age < \lceil 5/3\diam(G)\rceil $ & otherwise & $O(\diam(G) \cdot n^{1/3})$   & ratio of $2^{O(\ddim)}$\\ \cline{1-3}
\multirow{4}{*}{$\age \geq \lceil 5/3\diam(G)\rceil $}         & $\Omega(\sqrt{n/ \log n})$ & $O(\sqrt{n \cdot \log n})$ & improving these \\ \cline{2-3} 
& $\Omega(\log n) $,  & \multirow{2}{*}{$O\left(\sqrt[3]{\diam(G)\cdot n \cdot \log^2 n}\right)$} & results when \\ 
& $O(\sqrt{n/ \log n}) $ & & $\ddim = o(\log n)$.\\ \cline{2-3}
& otherwise & $O(\diam(G) \cdot n^{1/3})$ & [Theorem~\ref{thm:main-doubling}]\\ \hline
\end{tabular}
\caption{Summary of the approximation results from \cite{CDO25} for MAL as a function of the age bound $\age$ and the graph diameter $\diam(G)$.}
\label{tab:approx}
\end{table}
\end{document}